\documentclass[aps,prl,reprint,superscriptaddress,nofootinbib,floatfix,longbibliography]{revtex4-2}

\usepackage{amsmath,amssymb,bm}
\usepackage{graphicx}
\usepackage{booktabs}
\usepackage{siunitx}
\usepackage{hyperref}
\hypersetup{hidelinks}
\usepackage{orcidlink}

\begin{document}

\title{Orbital-Selective Control of Spin and Current Relaxation in Helical Magnets}

\author{Xujia Gong\orcidlink{0009-0007-9529-2278}}
\affiliation{International Research Centre MagTop, Institute of Physics, Polish Academy of Sciences,
Aleja Lotnik\'ow 32/46, PL-02668 Warsaw, Poland}

\author{Sahar Izadi Vishkayi\orcidlink{0000-0002-0314-1007}}
\affiliation{International Research Centre MagTop, Institute of Physics, Polish Academy of Sciences, Aleja Lotnik\'ow 32/46, PL-02668 Warsaw, Poland}

\author{Carmine Autieri\orcidlink{0000-0002-5008-8165}}
\email{autieri@magtop.ifpan.edu.pl}
\affiliation{International Research Centre MagTop, Institute of Physics, Polish Academy of Sciences, Aleja Lotnik\'ow 32/46, PL-02668 Warsaw, Poland}

\author{Meysam Bagheri Tagani\orcidlink{0000-0001-7065-3195}}
\email{mtagani@magtop.ifpan.edu.pl}
\affiliation{Department of Physics, University of Guilan, P. O. Box 41335-1914, Rasht, Iran}

\affiliation{International Research Centre MagTop, Institute of Physics, Polish Academy of Sciences, Aleja Lotnik\'ow 32/46, PL-02668 Warsaw, Poland}

\date{\today}
\begin{abstract}
The spin texture of a magnetic metal determines which electronic states carry spin, but not necessarily how long a spin polarization survives scattering. We show that orbital-selective nonmagnetic disorder can reverse the preferred scattering channel for relative spin retention without changing the underlying magnetic electronic structure. For a single-orbital helix without spin–orbit coupling, we derive an exact relation between the relative axial-spin population decay rate and the mean squared spin polarization on the Fermi surface. In multiorbital systems, initial and time-integrated responses probe different moments of the collision spectrum and can therefore favor different scattering channels. At fixed initial current-decay rate, combining complementary disorder channels can nearly double the integrated spin-to-current response ratio compared with either pure channel by suppressing distinct long-lived current contributions.A Wannier-based analysis of helical EuCuAs reveals
a pronounced orbital separation between transverse
spin and in-plane current, and demonstrates how their
relative relaxation varies with disorder composition.
Our findings identify the orbital character of disorder
as an additional degree of freedom for controlling
relative spin retention at fixed magnetic electronic
structure.
\end{abstract}

\maketitle

Generating a spin polarization and preserving it against scattering are two distinct requirements for spin transport. Compensated magnets, whose local moments sum to zero, offer an unusual route to the first: magnetic exchange can lift spin degeneracy without net magnetization~\cite{Smejkal2022,Krempasky2024,Jungwirth2026}. While altermagnets exhibit even-parity spin splitting, coplanar noncollinear $p$-wave magnets can exhibit odd-parity spin polarization, with opposite spin components at symmetry-related opposite momenta~\cite{Hayami2020,Hellenes2023,Brekke2024,Mitscherling2026,Sim2026}. Electrical switching of a $p$-wave magnet and the identification of commensurate helical metals, including recent spin-resolved spectroscopy of EuSi, have brought this physics into the experimental domain~\cite{Song2025,Yamada2025,Cheng2026}. Helical EuAuSb and the helical and broken-helical phases of EuIn$_2$As$_2$ extend this family~\cite{Sears2025,AlvarezPari2025}. Helices are not the only route to odd-parity spin textures: inversion breaking can produce effective $p$-wave or hybrid-parity states in other magnetic structures~\cite{Fakhredine2026,Gong2026}. The predicted large nonrelativistic Edelstein effect, i.e., current-induced spin polarization, in $p$-wave magnets~\cite{Chakraborty2025,AlvarezPari2025} motivates a separate question: how does the generated spin polarization survive scattering?

\begin{figure}[t]
 \centering
 \includegraphics[width=\columnwidth]{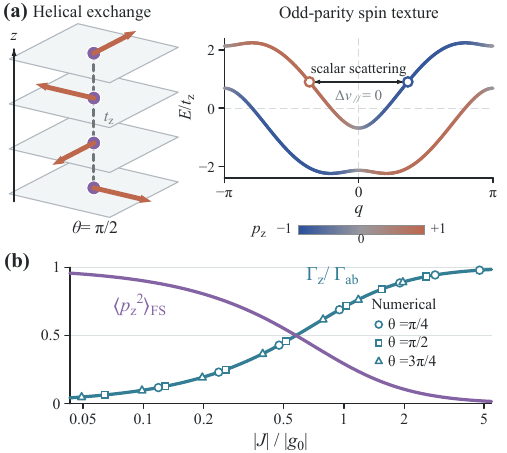}
 \caption{Exchange-generated spin polarization and axial population relaxation. (a) Coplanar spin helix ($\theta=\pi/2$) and single-orbital bands at fixed in-plane momentum, colored by physical axial polarization $p_z$ in the rotating spin frame. The arrow connects equal-energy states with opposite axial polarization and identical in-plane velocities. (b) Normalized axial population decay rate and mean squared axial polarization on the Fermi surface in the two-branch elastic model. Lines show Eq.~\eqref{eq:single} and its complement; symbols show numerical results for three helix angles.}
 \label{fig:helical}
\end{figure}

Spin relaxation depends on both the electronic spin character and the scattering process. In the Elliott--Yafet mechanism, spin mixing permits spin relaxation during momentum scattering, whereas in the D'yakonov--Perel' mechanism, momentum scattering interrupts spin precession in momentum-dependent effective fields~\cite{Elliott1954,Yafet1963,Dyakonov1971,Fabian1998,Fedorov2013,Baral2016}. Spatially varying exchange provides another source of spin relaxation in helical magnets~\cite{Ustinov2019,Ustinov2020,Lyapilin2021}. Recent studies have addressed spin relaxation in $d$-wave altermagnets and spin precession in unconventional magnets with Rashba spin--orbit coupling~\cite{Sun2025,Liu2026}. Collective relaxation modes have also been shown to govern electrically induced spin accumulation in chiral tellurium~\cite{Barts2025}.

While these studies establish the importance of spin mixing, magnetic exchange, and collective relaxation modes, spin and current need not be carried by the same orbital sectors of a magnetic metal. Can changing the orbital character of disorder alone qualitatively alter the relative relaxation of spin and current without modifying the underlying magnetic electronic structure?

Here we show that this is possible even in the absence of spin--orbit coupling. Starting from a single-orbital helix, we derive an exact relation between the mean squared axial-spin polarization on the Fermi surface and the axial-spin population decay rate relative to in-plane current decay. In a multiorbital helix, initial and time-integrated responses can favor opposite scattering channels because they probe different parts of the collective relaxation spectrum. Furthermore, complementary scattering channels can suppress distinct long-lived current contributions, yielding a larger integrated spin-to-current response ratio than either channel alone. Finally, the electronic structure of helical EuCuAs~\cite{May2023,Soh2024} illustrates the orbital separation of spin and current that enables such selective relaxation.

\emph{Microscopic origin of spin relaxation.---}Consider equivalent layers whose local moments rotate in the $xy$ plane by an angle $\theta$ between neighboring layers [Fig.~\ref{fig:helical}(a)]. Electrons hop between layers with amplitude $-t_z$ and experience an exchange field $J(\cos l\theta\,\sigma_x+\sin l\theta\,\sigma_y)$ on layer $l$, where $\sigma_{x,y,z}$ are physical-spin Pauli matrices. In the absence of spin--orbit coupling (SOC), a local spin rotation makes the exchange field uniform and transfers its spatial variation to the hopping~\cite{Sandratskii1991,Sandratskii1998,Brekke2024}. The resulting single-orbital Hamiltonian is
\begin{equation}
 h(q,\mathbf{k}_{\parallel})=\varepsilon_0 I+J\sigma_x+g(q)\sigma_z,
 \qquad g(q)=-g_0\sin q,
 \label{eq:helical}
\end{equation}
where $q$ is the dimensionless generalized momentum along the helix, $\mathbf{k}_{\parallel}=(k_x,k_y)$, $I$ is the spin identity, $\varepsilon_0=\epsilon+a k_{\parallel}^2-2t_z\cos q\cos(\theta/2)$, $a>0$, and $g_0=2t_z\sin(\theta/2)$. Here $\epsilon$ is an orbital energy offset and $a$ the in-plane dispersion coefficient. The two branches $\nu=\pm1$ have energies $E_\nu=\varepsilon_0+\nu\sqrt{J^2+g^2}$ and axial spin polarization $p_{\nu z}=\langle\sigma_z\rangle=\nu g/\sqrt{J^2+g^2}$, odd in $q$.

The spatial variation of exchange provides a nonrelativistic route to spin relaxation~\cite{Ustinov2019,Ustinov2020,Lyapilin2021}. Its microscopic origin is illustrated by the arrow in Fig.~\ref{fig:helical}(a): two equal-energy states of the same branch at $q$ and $-q$, with identical $\mathbf{k}_\parallel$, have opposite axial polarization but identical in-plane velocities $\mathbf{v}_\parallel=\hbar^{-1}\nabla_{\mathbf{k}_\parallel}E_\nu$. Their squared scalar-disorder spinor overlap is $1-p_{\nu z}^2$, so the transition can redistribute axial spin without changing in-plane current. The corresponding squared-spin-change weight $4p_{\nu z}^2(1-p_{\nu z}^2)$ is largest at intermediate spin mixing (Fig.~S1). This is a population transition, not a direct spin torque exerted by the scalar potential.

For weak, independent scalar point scatterers, elastic transitions between band populations obey $\dot f=-Lf$, with $(Lf)_i=\gamma\langle I_{ij}(f_i-f_j)\rangle_j$, where $u_i$ is the Fermi-surface eigenstate indexed by $i$, $I_{ij}=|\langle u_i|u_j\rangle|^2$, and $\gamma$ contains the disorder strength and density of states (Sec.~S1 of the Supplemental Material~\cite{Supplemental}). Here $f_i$ is a small occupation deviation divided by its equilibrium energy weight. The spin and current observables are $O_i=p_{iz}$ and $O_i=v_{i\mu}$ ($\mu=x,y$), respectively; the electron charge and $\hbar/2$ cancel from their normalized correlations. Let $\langle\cdot\rangle_{\rm FS}$ denote the normalized Fermi-surface average and inner product. With $\delta O=O-\langle O\rangle_{\rm FS}$, the normalized population autocorrelation is
\begin{equation*}
 C_O(t)=\frac{\langle\delta O,e^{-Lt}\delta O\rangle_{\rm FS}}{\langle(\delta O)^2\rangle_{\rm FS}}.
\end{equation*}
It measures the remaining observable after preparing an occupation imbalance proportional to $\delta O$. In linear response the intraband conductivity is proportional to the time transform of the current autocorrelation, weighted by the velocity variance and density of states~\cite{Kubo1957,Kim2019}; here we compare normalized decay rather than absolute conductivity. In particular, the initial decay rate $\Gamma_O=-\dot C_O(0)$ reads
\begin{equation*}
 \Gamma_O=\frac{\gamma\langle I_{ij}(O_i-O_j)^2\rangle_{ij}}{2\langle(\delta O)^2\rangle_{\rm FS}}.
\end{equation*}
The pair average uses the Fermi-surface measure for both states. Thus a collision contributes to current relaxation only insofar as it changes the velocity. For spin we use $\Gamma_z=\Gamma_{p_z}$; for current, $C_{ab}=(C_{v_x}+C_{v_y})/2$ and $\Gamma_{ab}=(\Gamma_{v_x}+\Gamma_{v_y})/2$. This definition retains scattering into as well as out of each state, and is distinct from a single-particle scattering rate. We consider the diagonal band-population response on time scales where the spin-split levels are resolved, rather than coherent spin precession. If both branches cross the Fermi level for every $q$, their equal radial density-of-states weights make axial spin and in-plane current exact collision eigenmodes. Consequently,
\begin{equation}
 \frac{\Gamma_z}{\Gamma_{ab}}=1-\langle p_z^2\rangle_{\rm FS}
 =\frac{|J|}{\sqrt{J^2+g_0^2}}.
 \label{eq:single}
\end{equation}
Equation~\eqref{eq:single} is an exchange-driven counterpart of the familiar dependence of spin relaxation on spin mixing~\cite{Elliott1954,Yafet1963,Baral2016,Kiss2016,Vollmar2017}. The two-level mixing is also closely related to that in the chiral-tellurium relaxon model~\cite{Barts2025}. In the present limit, however, the collision operator gives $\Gamma_{ab}=\gamma/2$ and $\Gamma_z=(\gamma/2)(1-\langle p_z^2\rangle_{\rm FS})$ exactly. The total escape rate is the same for every state; the difference arises because scattering into other states retains part of the axial polarization, whereas the corresponding current contribution cancels by in-plane angular symmetry. Figure~\ref{fig:helical}(b) shows that the normalized spin decay decreases as the axial spin character increases. The curves for different helix pitches collapse onto the same law in $|J|/|g_0|$. At fixed $J$, a change in pitch changes $g_0$ and therefore the relative decay (Fig.~S1). This solvable limit provides a reference for identifying the additional physics introduced by orbital-selective scattering.

\begin{figure*}[t]
 \centering
 \includegraphics[width=\textwidth]{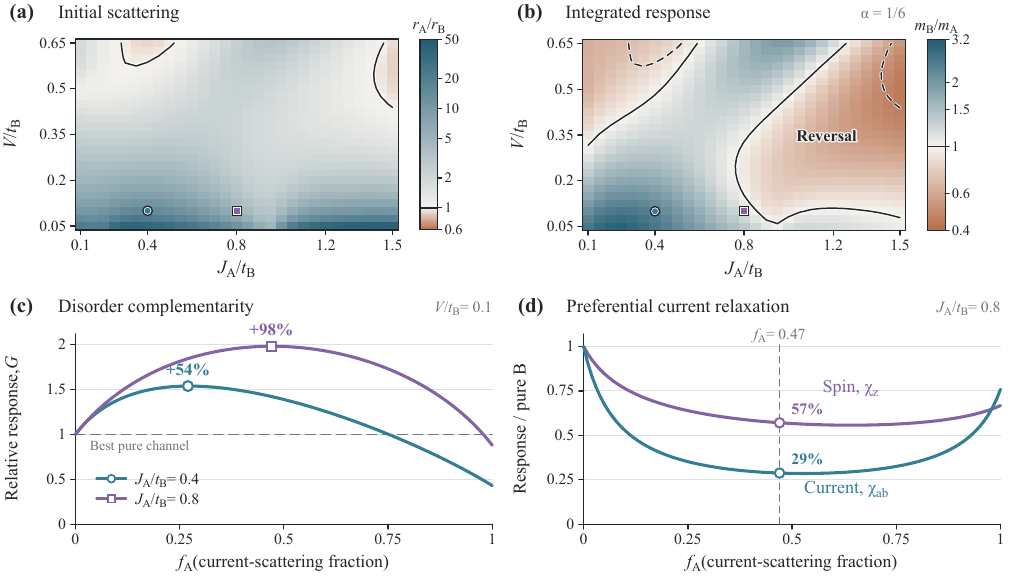}
 \caption{Orbital-selective relaxation and disorder complementarity in a multiorbital helical magnet. (a) Initial spin/current scattering contrast $r_A/r_B$ and (b) integrated response contrast $m_B/m_A$ at $\alpha=1/6$ as functions of exchange $J_A$ and hybridization $V$. Solid contours denote unity of the respective ratios; dashed contours in (b) reproduce the unity boundary of (a). Reversal occurs for $r_A/r_B>1$ and $m_B/m_A<1$. (c) Integrated response relative to the better pure channel for $V/t_B=0.1$ and two exchange strengths, marked by the circle and square in (a,b). (d) Spin and current responses normalized separately to pure $B$ for $J_A/t_B=0.8$. The fraction $f_A$ denotes the contribution of channel $A$ to the initial current decay; $G=m(f_A)/\max[m(0),m(1)]$. The model has $\theta=\pi/2$, $E_F/t_B=1$ and zero SOC; remaining parameters are given in Sec.~S2.}
 \label{fig:orbital}
\end{figure*}

\emph{Orbital-selective relaxation.---}The single-orbital relation ceases to be sufficient when scattering can distinguish electronic orbital sectors. We introduce two orbitals $A,B$ per layer, with respective exchange couplings $J_o$, interlayer hoppings $t_{z,o}$, in-plane dispersion coefficients $a_o$, and offsets $\epsilon_o$ ($o=A,B$). The Hamiltonian is
\begin{equation}
 H=\begin{pmatrix}h_A&VI\\VI&h_B\end{pmatrix},\qquad
 I_{ij}^{(s)}=|\langle u_i|P_s|u_j\rangle|^2,
 \label{eq:orbital}
\end{equation}
where $h_o$ has the form of Eq.~\eqref{eq:helical}, $V$ hybridizes the orbitals, and $P_s=|s\rangle\langle s|\otimes I$ selects orbital $s=A,B$. The states $u_i,u_j$ lie on the Fermi surface. The scattering intensity $I_{ij}^{(s)}$ enters the elastic population collision operator (Sec.~S2). We compare an exchange-active sector with a more dispersive itinerant sector ($J_B=0$, $a_A<a_B$), varying $J_A$ and $V$ in units of the reference energy $t_B$ ($a_B/t_B=1$ in lattice units). The clean electronic structure is identical for the two scattering channels. Their different action can be understood by writing $I_{ij}^{(s)}$ as the product of the occupations of orbital $s$ in the two states and the squared overlap of their normalized orbital-projected spinors. Both factors are essential: states with the same orbital weight can scatter differently when their local spinors differ. Furthermore, the two sectors have different band velocities and density-of-states weights, so the states carrying a large spin polarization need not be the same ones that dominate the current.

For each channel, we normalize the collision operator by its initial in-plane current decay rate, so that time $\tau=\Gamma_{ab,s}t$ is measured on the same initial-current relaxation scale. For a normalized spin or current autocorrelation $C_{O,s}(\tau)$, define
\begin{equation}
 \begin{gathered}
 \chi_{O,s}(\alpha)=\int_0^\infty e^{-\alpha\tau}C_{O,s}(\tau)d\tau,\\
 r_s=\frac{\Gamma_{z,s}}{\Gamma_{ab,s}},\qquad
 m_s=\frac{\chi_{z,s}}{\chi_{ab,s}}.
 \end{gathered}
 \label{eq:responses}
\end{equation}
where $\alpha$ is a dimensionless inverse observation scale and $\chi_{ab,s}=(\chi_{v_x,s}+\chi_{v_y,s})/2$. A positive $\alpha$ weights the response over a characteristic time $1/(\alpha\Gamma_{ab,s})$; we use $\alpha=1/6$ in Fig.~2. This is a Laplace-weighted correlation, not an additional scattering process or a real-frequency conductivity. The current normalization compares channels at equal initial current decay, not necessarily equal dc resistivity. Smaller $r_s$ indicates weaker initial spin decay relative to current, whereas larger $m_s$ indicates greater relative integrated spin response. Figure~\ref{fig:orbital}(a) shows that the initial criterion favors $B$ ($r_A/r_B>1$) over most of the exchange--hybridization parameter space. Yet Fig.~\ref{fig:orbital}(b) reveals an extended region where $m_B/m_A<1$ at $\alpha=1/6$: the integrated response favors $A$ instead.

This reversal reflects the distribution of spin and current among collective decay modes~\cite{Cepellotti2016,Barts2025}, rather than a change of spin texture. A decay mode is an occupation pattern on the Fermi surface that relaxes exponentially; a spin or current preparation can excite many such patterns. For nonnegative mode weights $w_{On,s}$ summing to one and normalized decay rates $\lambda_{n,s}$, the initial slope $\gamma_{O,s}=\sum_n w_{On,s}\lambda_{n,s}$ and $\chi_{O,s}=\sum_n w_{On,s}/(\alpha+\lambda_{n,s})$ emphasize different parts of the spectrum. Introducing $h_{O,s}=(\alpha+\gamma_{O,s})\chi_{O,s}\geq1$ and $\mathcal H_s=h_{z,s}/h_{ab,s}$ gives
\begin{equation}
 \frac{m_B}{m_A}=\frac{\alpha+r_A}{\alpha+r_B}
 \frac{\mathcal H_B}{\mathcal H_A}.
 \label{eq:spectral_ratio}
\end{equation}
Here $\gamma_{z,s}=r_s$ and $\gamma_{ab,s}=1$. The factor $h_{O,s}$ compares the actual integrated correlation with that of a single exponential with the same initial slope. While fast modes contribute strongly to the initial slope, even a small weight of slowly decaying modes can dominate the integrated correlation. For example, at $J_A/t_B=1.2$ and $V/t_B=0.35$, the initial quotients are $r_A\simeq0.53$ and $r_B\simeq0.34$, favoring $B$. However, the current spectrum of $B$ yields a much larger enhancement of the integrated current response than of the spin response. The relative spectral correction $\mathcal H_B/\mathcal H_A\simeq0.44$ outweighs the initial-rate factor of 1.36, so $m_B/m_A\simeq0.59$. Thus a smaller initial spin/current decay ratio does not necessarily imply a larger integrated spin/current response. The reversal also occurs in the zero-frequency population limit (Fig.~S4). Pitch and filling shift the relative contributions of the orbital sectors, and spin--orbit coupling changes the response of different spin components (Figs.~S2 and S3).

\emph{Disorder complementarity.---}Independent scattering channels add at the collision-operator level, not generally at the level of integrated transport responses~\cite{Cepellotti2016,Kim2019}. Let $\widetilde K_A,\widetilde K_B$ be the current-normalized operators and $\widetilde K(f_A)=f_A\widetilde K_A+(1-f_A)\widetilde K_B$, where $f_A$ is the fraction of initial current decay due to $A$. For independent impurities with Born strengths $c_A,c_B$ (concentration times squared potential strength), $f_A=c_A\Gamma_{ab,A}/(c_A\Gamma_{ab,A}+c_B\Gamma_{ab,B})$; thus $f_A$ is not generally the impurity concentration. Although $r(f_A)=f_A r_A+(1-f_A)r_B$, the integrated response depends on the inverse of $\alpha I+\widetilde K(f_A)$. Figure~\ref{fig:orbital}(c) shows that $m(f_A)/\max[m(0),m(1)]$ exceeds unity: for $V/t_B=0.1$ the optimum sampled mixtures enhance this ratio by about 54\% and 98\% for $J_A/t_B=0.4$ and $0.8$, respectively. At the latter optimum, the spin and current responses retain about 57\% and 29\% of their pure-$B$ values [Fig.~\ref{fig:orbital}(d)]. Each pure channel leaves a different subset of current-carrying states relatively weakly scattered; the mixture removes these current bottlenecks more effectively than it suppresses spin correlations (Sec.~S5). The two subsets carry nearly equal current-preparation weight in this example, but the subset weakly scattered by $B$ accounts for about 92\% of its integrated current response. The analogous weakly scattered subset for $A$ accounts for about 89\% of its response. Combining the channels suppresses both contributions.

The mechanism can be understood from a simple spectrum: suppose two equally weighted current modes have rates $(\epsilon,\Lambda)$ for one channel and $(\Lambda,\epsilon)$ for the other ($0<\epsilon<\Lambda$), while a spin mode has the same decay rate in both. The initial current rate remains $(\epsilon+\Lambda)/2$ for all mixtures, yet the integrated current response is smallest at an equal mixture, where the two rates coincide. Taking the rates in the current-normalized units, so $(\epsilon+\Lambda)/2=1$, the relative integrated spin/current response then exceeds either endpoint by a factor $1+(\Lambda-\epsilon)^2/[4(\alpha+\Lambda)(\alpha+\epsilon)]$ (Sec.~S5). The effect therefore requires neither a change of spin texture nor noncommuting collision operators. In our microscopic model, the enhancement is strongest when slowly decaying modes contribute substantially to the response (Fig.~S5). It concerns spin retention relative to current, rather than an absolute increase of spin lifetime.

\begin{figure}[t]
 \centering
 \includegraphics[width=\columnwidth]{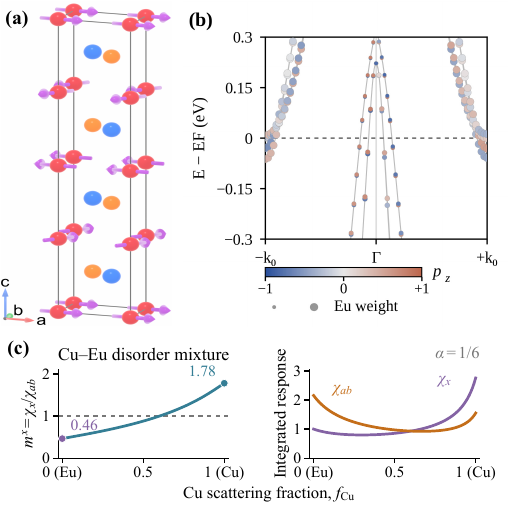}
 \caption{Orbital-selective spin response in helical EuCuAs. (a) Adopted four-layer magnetic cell (Eu red, Cu blue, As orange; purple arrows denote Eu moments). (b) Spinor Wannier bands along $-\mathbf{k}_0\to\Gamma\to+\mathbf{k}_0$, with $\mathbf{k}_0=(0,1/2,1/7)$ in magnetic reciprocal coordinates. Color denotes the axial physical-spin polarization $p_z=\langle\Sigma_z\rangle$ ($\Sigma_z=2S_z/\hbar$); marker area encodes Eu-assigned Wannier occupation. (c) Integrated transverse spin/current response
$m^x=\chi_x/\chi_{ab}$ (left) and the corresponding
spin and current responses (right) as functions of
the Cu scattering fraction $f_{\mathrm{Cu}}$ at
$T=10$ K and $\alpha=1/6$ in the finite-energy-bin
population model. The total initial current-decay
rate is normalized to unity. The dashed line
indicates $m^x=1$.}
 \label{fig:material}
\end{figure}

\emph{Orbital selection in helical EuCuAs.---}
The orbital separation between spin- and current-active states provides a microscopic basis for controlling their relative relaxation through disorder. To examine this mechanism in a realistic material, we consider EuCuAs, whose helical magnetic order and magnetotransport properties have been established experimentally~\cite{May2023,Soh2024,Roychowdhury2023,May2024}. We adopt a commensurate four-layer approximation to the experimental helix, with successive $90^\circ$ rotations of the Eu moments [Fig.~\ref{fig:material}(a)]. Density functional theory including SOC and a Hubbard correction on Eu $4f$ states is combined with a 140-spinor Wannier representation of the Hamiltonian and physical-spin operators~\cite{Kresse1996,Dudarev1998,Souza2001,Pizzi2020} (Sec.~S6).

The electronic structure reveals the coexistence of Eu-rich and more itinerant states near the Fermi level [Fig.~\ref{fig:material}(b)]. We characterize their orbital composition by the Eu-assigned Wannier weight $q_{i,\mathrm{Eu}}=\sum_{a\in\mathrm{Eu}}\langle u_i|P_{\mathrm{Eu},a}|u_i\rangle$, where $P_{s,a}$ projects onto the Wannier functions assigned to site $a$ of species $s$. In the near-Fermi shell, states with $q_{i,\mathrm{Eu}}>1/2$ account for approximately 89\% of the transverse ($x$) spin-population variance but only 23\% of the $x$-velocity variance (Fig.~S7). For axial spin, the corresponding Eu-rich contribution is 44\%. We therefore focus on transverse spin, for which the orbital separation between spin and current is particularly pronounced. SOC allows a finite diagonal transverse-spin preparation, which is absent in the ideal nonrelativistic helix (Sec.~S3).

For independent site-centered scalar perturbations, the scattering intensity can be written exactly as
\begin{equation}
 I_{ij}^{(s)}=\sum_{a\in s}q_{i,s,a}q_{j,s,a}
 |\langle\phi_{i,s,a}|\phi_{j,s,a}\rangle|^2,
 \label{eq:material_overlap}
\end{equation}
where $q_{i,s,a}=\langle u_i|P_{s,a}|u_i\rangle$ and $|\phi_{i,s,a}\rangle=P_{s,a}|u_i\rangle/\sqrt{q_{i,s,a}}$ for nonzero occupation. This expression separates the orbital weight accessible to the scattering potential from the compatibility of the projected local electronic states. The orbital occupations yield a larger initial transverse spin/current decay ratio for Eu-centered than for Cu-centered scattering, while local-state overlaps further enhance this contrast (Fig.~S8). Transverse spin also contains substantial interband matrix elements~\cite{Baral2016,Vollmar2017,Xu2020}. For a low-energy spin preparation, the population contribution dominates the integrated response within the projected-jump description (Fig.~S9 and Sec.~S7).

The orbital selectivity is also reflected in the collective relaxation spectrum. In the near-Fermi shell, Cu-centered scattering retains a larger weight of slowly decaying transverse spin modes than Eu-centered scattering (Fig.~S10). Figure~\ref{fig:material}(c) shows the evolution of the integrated transverse population response $m^x=\chi_x/\chi_{ab}$ with the Cu-centered scattering fraction $f_{\mathrm{Cu}}$ at 10 K and $\alpha=1/6$ (Sec.~S8). Here $f_{\mathrm{Cu}}$ denotes the Cu contribution to the initial current-decay rate, which is held fixed across the mixtures. Increasing this contribution continuously enhances relative spin retention. Interestingly, the integrated current response exhibits a minimum at an intermediate disorder composition, reflecting the suppression of long-lived current contributions by the combined scattering channels. However, the accompanying reduction of transverse spin memory prevents the mixture from exceeding the relative response of pure Cu-centered scattering. Together with Fig.~\ref{fig:multi}, these results reveal that the effectiveness of complementary disorder is governed by the balance between the suppression of current correlations and the retention of spin memory. The orbital character of disorder thus provides a means of continuously controlling relative spin retention at fixed magnetic electronic structure.

In conclusion, the magnetic spin texture alone does not determine relative spin and current relaxation in a multiorbital helix. The scattering potential selects the electronic states participating in relaxation, while the collective decay spectrum determines how long their contributions persist. This gives rise to a reversal of scattering-channel preference between initial and time-integrated responses. Furthermore, complementary disorder channels can enhance relative spin retention by preferentially suppressing long-lived current correlations. Our analysis of EuCuAs reveals a pronounced orbital separation between spin and current and demonstrates how their relative relaxation can be continuously controlled through disorder composition. These findings suggest an experimental comparison of time-resolved electronic spin polarization and the intraband conductivity spectrum in samples with different dilute nonmagnetic defect environments~\cite{Buhlmann2020,Walther2007}. Comparisons at matched initial current-decay rates, with independently characterized magnetic order and carrier density, could distinguish enhanced spin retention from preferential suppression of current memory. The orbital character of disorder thus provides an
independent degree of freedom for controlling the
collective relaxation of spin and current in
unconventional magnets.

\begin{acknowledgments}
M.B.T. acknowledges support from the Polish National Agency for Academic Exchange (NAWA) under the ULAM program, project BPN/ULM/2025/1/00156/U/00001, and from the Iran National Science Foundation under project 40506767. This work was supported by the Foundation for Polish Science Project ``MagTop,'' FENG.02.01-IP.05-0028/23, co-financed by the European Union under the European Funds for a Smart Economy Program 2021--2027. We acknowledge computing resources of the Interdisciplinary Centre for Mathematical and Computational Modelling, University of Warsaw (grants g91-1418, g91-1419, g96-1808, g96-1809, and g103-2540), and the Poznan Supercomputing and Networking Center (grants pl0267-01, pl0365-01, pl0807, and pl0471-01). We acknowledge the use of AI assistance, ChatGPT (OpenAI; GPT-6.2), in refining the language and clarity of this manuscript.
\end{acknowledgments}

\paragraph*{Data availability.---}
The numerical data and analysis scripts retained for the model and Wannier-based calculations are available from the corresponding authors upon reasonable request.

\nocite{Blochl1994,Gorini1976,Kresse1999,Lindblad1976,Marzari1997,PBE1996}
\bibliography{references_main}

\end{document}


\title{Supplemental Material for Orbital-Selective Control of Spin and Current Relaxation in Helical Magnets}

\author{Xujia Gong\orcidlink{0009-0007-9529-2278}}
\affiliation{International Research Centre MagTop, Institute of Physics, Polish Academy of Sciences,
Aleja Lotnik\'ow 32/46, PL-02668 Warsaw, Poland}

\author{Sahar Izadi Vishkayi\orcidlink{0000-0002-0314-1007}}
\affiliation{International Research Centre MagTop, Institute of Physics, Polish Academy of Sciences, Aleja Lotnik\'ow 32/46, PL-02668 Warsaw, Poland}

\author{Carmine Autieri\orcidlink{0000-0002-5008-8165}}
\email{autieri@magtop.ifpan.edu.pl}
\affiliation{International Research Centre MagTop, Institute of Physics, Polish Academy of Sciences, Aleja Lotnik\'ow 32/46, PL-02668 Warsaw, Poland}

\author{Meysam Bagheri Tagani\orcidlink{0000-0001-7065-3195}}
\email{mtagani@magtop.ifpan.edu.pl}
\affiliation{Department of Physics, University of Guilan, P. O. Box 41335-1914, Rasht, Iran}

\affiliation{International Research Centre MagTop, Institute of Physics, Polish Academy of Sciences, Aleja Lotnik\'ow 32/46, PL-02668 Warsaw, Poland}

\date{\today}
\maketitle
\setcounter{secnumdepth}{1}
\renewcommand{\thesection}{S\arabic{section}}
\renewcommand{\thefigure}{S\arabic{figure}}
\renewcommand{\thetable}{S\arabic{table}}
\renewcommand{\theequation}{S\arabic{equation}}

\section{Helical exchange and the single-orbital relaxation law}
\label{sec:smhelix}

Consider equivalent layers with a coplanar exchange field whose direction rotates by $\theta$ between consecutive layers. We use a mixed representation, with in-plane momentum $\mathbf k_\parallel=(k_x,k_y)$ and layer index $l$. The Hamiltonian in the laboratory spin basis is
\begin{align}
 H={}&\sum_l c_l^\dagger\left[(\epsilon+a k_\parallel^2)I+
 J(\cos l\theta\,\sigma_x+\sin l\theta\,\sigma_y)\right]c_l\nonumber\\
 &-t_z\sum_l(c_{l+1}^\dagger c_l+\mathrm{H.c.}).
 \label{eq:sm_real}
\end{align}
Here $\epsilon$ is an orbital energy offset, $a$ is the positive in-plane dispersion coefficient, $J$ is the exchange energy, $t_z$ is the hopping energy, $\theta$ is the relative orientation of consecutive local moments, and H.c. denotes Hermitian conjugation. We adopt a layer spacing $d$ and dimensionless generalized momentum $q$ (the physical wave number is $q/d$ in the rotating frame). The local rotation $c_l=U_l d_l$, $U_l=\exp(-il\theta\sigma_z/2)$, uses the spin-spiral construction~\cite{Sandratskii1991,Sandratskii1998}. It gives
\begin{align}
 U_l^\dagger(\cos l\theta\,\sigma_x+\sin l\theta\,\sigma_y)U_l&=\sigma_x,\\
 U_{l+1}^\dagger U_l&=e^{i\theta\sigma_z/2}.
\end{align}
With $d_l=N_l^{-1/2}\sum_q e^{iql}d_q$ ($N_l$ is the number of layers), the hopping becomes
\begin{align}
 -t_z(e^{-iq}e^{i\theta\sigma_z/2}+e^{iq}e^{-i\theta\sigma_z/2})
 &=-2t_z\cos q\cos(\theta/2)I-2t_z\sin q\sin(\theta/2)\sigma_z.
\end{align}
Thus $h=\varepsilon_0 I+J\sigma_x+g(q)\sigma_z$, where $\varepsilon_0=\epsilon+a k_\parallel^2-2t_z\cos q\cos(\theta/2)$ and $g(q)=-g_0\sin q$, $g_0=2t_z\sin(\theta/2)$. This spin-dependent hopping is induced by the local change of basis, not by microscopic SOC. For a commensurate spiral with $L\theta=2\pi n$, the laboratory Bloch phase over $L$ layers is $e^{i(Lq+n\pi)}$; $q$ is therefore not the folded magnetic-cell momentum. The combined translation and spin rotation allows continuous pitch in the nonrelativistic model.

Let $D_q=\sqrt{J^2+g(q)^2}$ and let $|u_{\nu q}\rangle$ be a normalized eigenstate with branch index $\nu=\pm1$. The eigenspectrum and spinor projector are
\begin{align}
 E_{\nu q}&=\varepsilon_0+\nu D_q,\\
 \rho_{\nu q}=|u_{\nu q}\rangle\langle u_{\nu q}|&=\frac12(I+\mathbf{n}_{\nu q}\cdot\boldsymbol{\sigma}),\qquad
 \mathbf{n}_{\nu q}=\frac{\nu}{D_q}(J,0,g(q)).
 \label{eq:sm_bloch}
\end{align}
The physical axial spin is $S_z=(\hbar/2)\sigma_z$. Since $U_l$ commutes with $\sigma_z$, the dimensionless laboratory axial polarization is $p_{\nu z}=n_{\nu q,z}$. Its sign reverses under $q\to-q$ because $h(-q)=\sigma_x h(q)\sigma_x$ at fixed $\mathbf{k}_\parallel$. The rotating-frame transverse polarization $n_x$ is instead rotated by $l\theta$ in the laboratory frame. For a noncollinear commensurate helix, the layer average of the transverse polarization vanishes in a generalized-Bloch eigenstate; uniform transverse spin may still have interband matrix elements in the folded magnetic cell. This distinction is essential for interpreting Fig.~S3.

\begin{figure}[htbp]
 \centering\includegraphics[width=0.98\linewidth]{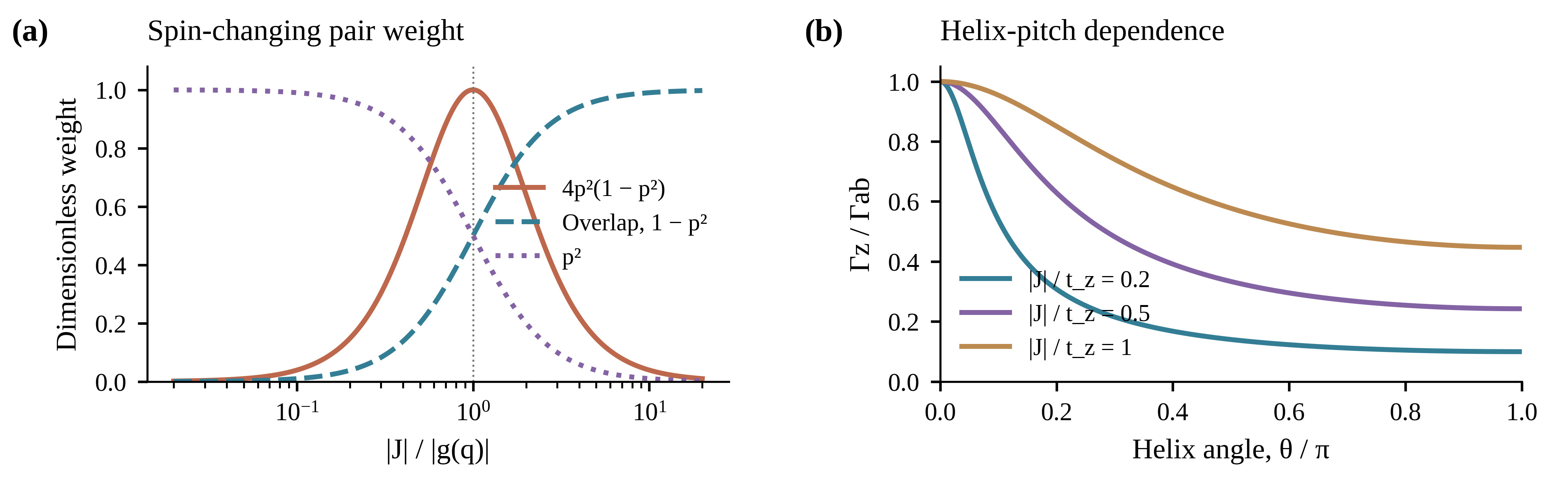}
 \caption{Helical exchange, spin mixing and pitch dependence. (a) Same-branch, opposite-$q$ spinor overlap, axial polarization squared and spin-changing pair weight versus $|J|/|g(q)|$. (b) Exact normalized axial population decay rate versus pitch at the indicated exchange energies in the two-branch parabolic model. The endpoints are interpreted as described in the text.}
 \label{fig:sm1}
\end{figure}

Consider independent spin-independent local scatterers $H_{\rm dis}=\sum_l\int d^2r_\parallel\,v_l(\mathbf{r}_\parallel)c_l^\dagger c_l$, with an isotropic point-scatterer ensemble and no intersite correlations. The local rotation cancels from the scalar vertex. In the Born approximation, the spinor contribution to the elastic transition probability is
\begin{equation}
 I_{ij}=|\langle u_i|u_j\rangle|^2=\mathrm{Tr}(\rho_i\rho_j)=\frac{1+\mathbf{n}_i\cdot\mathbf{n}_j}{2}.
 \label{eq:sm_overlap}
\end{equation}
The factor follows from $\mathrm{Tr}\,\sigma_a=0$ and $\mathrm{Tr}(\sigma_a\sigma_b)=2\delta_{ab}$. Here $i,j$ label complete momentum and branch states. For a same-branch pair at $q,-q$ with identical $\mathbf{k}_\parallel$, the energies and in-plane velocities coincide while $p_{jz}=-p_{iz}$. Substitution gives
\begin{equation}
 I_{q,-q}=1-p_z^2=\frac{J^2}{J^2+g^2},\qquad
 I_{q,-q}(p_{iz}-p_{jz})^2=4p_z^2(1-p_z^2).
 \label{eq:sm_pair}
\end{equation}
The latter expression is maximal at $p_z^2=1/2$ ($|J|=|g(q)|$) and vanishes both when the states are orthogonal and when they carry no axial spin [Fig.~\ref{fig:sm1}(a)]. Scalar disorder redistributes exchange-mixed eigenstate populations without exerting a direct spin torque~\cite{Ustinov2020,Lyapilin2021,Baral2016}.

We consider elastic scattering of band populations at the Fermi energy $E_F$ in the weak-disorder secular limit, with electronic level splittings resolved on the scattering scale. Let $\langle F\rangle_{\rm FS}$ denote the normalized measure obtained by integrating $F\delta(E_{\nu q}-E_F)$ over $\mathbf{k}_\parallel,q,\nu$. The radial integral for each positive radius is
\begin{align}
 \int_0^\infty k_\parallel dk_\parallel\,\delta(ak_\parallel^2+E_{\nu q}(0)-E_F)
 &=\frac{1}{2a}\,\Theta[E_F-E_{\nu q}(0)].
 \label{eq:sm_radial}
\end{align}
Here $\Theta$ is the step function. When $E_F>E_{\nu q}(0)$ for both branches and every $q$, the measure reduces to an equal branch and uniform momentum/azimuthal average,
\begin{equation}
 \langle F\rangle_{\rm FS}=\frac12\sum_{\nu=\pm1}\int_{-\pi}^{\pi}\frac{dq}{2\pi}\int_0^{2\pi}\frac{d\varphi}{2\pi}F_{\nu q\varphi}.
\end{equation}
Elastic Fermi-golden-rule scattering (with all common disorder-strength and density-of-states factors collected in a positive rate $\gamma$) produces the linear population equation $\dot f=-Lf$,
\begin{equation}
 (Lf)_i=\gamma\langle I_{ij}(f_i-f_j)\rangle_j.
 \label{eq:sm_L}
\end{equation}
In this equation $f$ denotes the occupation deviation divided by its equilibrium energy weight. Detailed balance makes $L$ self-adjoint in the normalized Fermi-surface inner product and its quadratic form nonnegative:
\begin{equation}
 \langle f,Lf\rangle_{\rm FS}=\frac{\gamma}{2}\langle I_{ij}|f_i-f_j|^2\rangle_{ij}\geq0.
 \label{eq:sm_dirichlet}
\end{equation}
The constant population is a zero mode, expressing particle-number conservation. This formulation is related to the collective-mode treatment of collision operators~\cite{Barts2025,Cepellotti2016}. For a real observable $O_i$, write $\delta O=O-\langle O\rangle_{\rm FS}$ and define
\begin{equation}
 C_O(t)=\frac{\langle\delta O,e^{-Lt}\delta O\rangle_{\rm FS}}{\langle(\delta O)^2\rangle_{\rm FS}},\qquad
 \Gamma_O=-\dot C_O(0)=\frac{\langle\delta O,L\delta O\rangle_{\rm FS}}{\langle(\delta O)^2\rangle_{\rm FS}}.
 \label{eq:sm_rate}
\end{equation}
For spin we take $O=p_z$, and for current $O=v_\mu$. The linearized Boltzmann equation gives the intraband conductivity~\cite{Kubo1957,Kim2019},
\begin{equation}
 \sigma_{\mu\mu}^{\rm intra}(\omega)=e^2\mathcal D(E_F)\langle v_\mu^2\rangle_{\rm FS}
 \int_0^\infty dt\,e^{i\omega t} C_{v_\mu}(t),
\end{equation}
where $e$ is the elementary charge, $\mathcal D(E_F)$ the density of states per volume, and an infinitesimal positive damping is understood. The velocity-difference factor in Eq.~\eqref{eq:sm_dirichlet} selects the transitions that relax current. We use $C_{ab}=(C_{v_x}+C_{v_y})/2$ and $\Gamma_{ab}=(\Gamma_{v_x}+\Gamma_{v_y})/2$.

Both branches have equal weight, so $\langle\mathbf n\rangle=0$ and the out-scattering rate is $\gamma\langle I_{ij}\rangle_j=\gamma/2$. Also $\langle p_z\rangle=0$ and $\langle n_xp_z\rangle=0$ by parity. Inserting Eq.~\eqref{eq:sm_overlap} into Eq.~\eqref{eq:sm_L} gives
\begin{align}
 (Lp_z)_i&=\frac{\gamma}{2}\left[p_{iz}-\langle p_z\rangle-\mathbf n_i\cdot\langle\mathbf n p_z\rangle\right]\nonumber\\
 &=\frac{\gamma}{2}\left(1-\langle p_z^2\rangle_{\rm FS}\right)p_{iz}.
 \label{eq:sm_spinmode}
\end{align}
For $v_x=2ak_\parallel\cos\varphi/\hbar$ and $v_y=2ak_\parallel\sin\varphi/\hbar$, the in-scattering term vanishes after azimuthal integration because $I_{ij}$ is independent of azimuth. Hence $Lv_{x,y}=(\gamma/2)v_{x,y}$, and $\Gamma_{ab}=\gamma/2$. The remaining average is
\begin{align}
 1-\langle p_z^2\rangle_{\rm FS}
 &=\frac{1}{2\pi}\int_{-\pi}^{\pi}\frac{J^2\,dq}{J^2+g_0^2\sin^2q}\nonumber\\
 &=\frac{2J^2}{\pi}\int_0^\infty\frac{du}{J^2+(J^2+g_0^2)u^2}
 =\frac{|J|}{\sqrt{J^2+g_0^2}},
 \label{eq:sm_integral}
\end{align}
where $u=\tan q$ on the first quadrant. Equations~\eqref{eq:sm_spinmode} and \eqref{eq:sm_integral} yield the main-text rate relation. The axial and current correlations are each single exponentials in this limit. For nonzero rates, the infinite-time integrals obey $T_z/T_{ab}=\Gamma_{ab}/\Gamma_z$. At a finite Laplace scale $\alpha$ in time units $\Gamma_{ab}^{-1}$, the corresponding ratio is $(1+\alpha)/(r_z+\alpha)$ with $r_z=\Gamma_z/\Gamma_{ab}$.

Figure~\ref{fig:sm1}(b) shows that increasing $|\sin(\theta/2)|$ at fixed $J/t_z$ increases the axial field and suppresses relative axial population decay. Chirality reversal changes the sign of $g$ and $p_z$ but leaves the scalar-channel axial response unchanged. At $J=0$, physical $S_z$ is conserved. For $g_0=0$ and $J\ne0$ the axial population variance vanishes, and Eq.~\eqref{eq:sm_integral} gives only a limiting value. The collinear endpoint $\theta=\pi$ is understood in the rotating-frame population representation. 

For Fig.~1(a), we use $(t_z,J,\theta)=(0.55,0.4,\pi/2)$, $k_\parallel=\epsilon=0$ and the upper-branch pair $q=\pm1.15$. Figure~1(b) uses $t_z=0.55$, $a=0.8$, $\epsilon=0$, $E_F=4$ and $\theta=\pi/4,\pi/2,3\pi/4$; both branches intersect the Fermi energy throughout the generalized Brillouin zone. 

\section{Multiorbital extension: helix pitch and electronic filling}
\label{sec:sm_multi}

Introduce two orbitals $A,B$ per layer with spin-independent hybridization $V$. In the rotating frame at zero SOC,
\begin{align}
 H(q,\mathbf{k}_\parallel)&=\begin{pmatrix}h_A&VI\\VI&h_B\end{pmatrix}=H_z(q)+k_\parallel^2 D,\\
 h_o&=(\epsilon_o+a_o k_\parallel^2-2t_{z,o}\cos q\cos(\theta/2))I+J_o\sigma_x
 -2t_{z,o}\sin q\sin(\theta/2)\sigma_z,\\
 D&=\mathrm{diag}(a_A,a_A,a_B,a_B),\qquad o=A,B.
 \label{eq:sm_twoorb}
\end{align}
Here $a_o>0$ specifies in-plane dispersion, $\epsilon_o$ the orbital offset, and $J_o,t_{z,o}$ the orbital-dependent exchange and interlayer hopping. The model momenta are dimensionless (length measured in a common lattice unit), and $t_B$ denotes the reference energy used in the plots, chosen such that $a_B/t_B=1$. The baseline parameters, in units of $t_B$, are
\begin{equation}
 (a_A,a_B)=(0.25,1),\quad (t_{z,A},t_{z,B})=(0.4,0.55),\quad
 (\epsilon_A,\epsilon_B)=(0.15,-0.15),\quad J_B=0.
 \label{eq:sm_modelpars}
\end{equation}
Unless varied, $E_F/t_B=1$ and $\theta=\pi/2$. Exchange $J_A$ and hybridization $V$ are varied independently.

For positive-definite $D$, let $\phi_i$ be a normalized eigenvector of the Fermi-radius problem
\begin{equation}
 D^{-1/2}[E_F I_4-H_z(q)]D^{-1/2}\phi_i=k_{\parallel,i}^2\phi_i,
 \label{eq:sm_radius}
\end{equation}
where $I_4$ is the four-dimensional identity. Each positive eigenvalue defines a Fermi circle, with normalized physical spinor $u_i=D^{-1/2}\phi_i/\|D^{-1/2}\phi_i\|$. From the Hellmann--Feynman derivative, $dE_i/d(k_\parallel^2)=d_i=\langle u_i|D|u_i\rangle$. Radial integration of the energy delta function gives a factor $1/(2d_i)$. Thus the normalized weights $w_i$ are proportional to $1/d_i$ times the momentum quadrature weight, with $\sum_iw_i=1$. The in-plane speed is $v_i=2k_{\parallel,i}d_i/\hbar$ in the chosen length unit, and the axial spin population is $p_i=\langle u_i|I_{\rm orb}\otimes\sigma_z|u_i\rangle$ ($I_{\rm orb}$ is the orbital identity). For either orbital, the elastic point-scattering intensity is
\begin{equation}
 I_{ij}^{(s)}=|\langle u_i|P_s|u_j\rangle|^2,\qquad
 P_s=|s\rangle\langle s|\otimes I,\quad s=A,B.
\end{equation}
The sum over independent physical sites is implicit in this unfolded representation; the common layer-normalization factor cancels from each current-normalized response. After azimuthal integration, the symmetric representation of the collision operator for azimuth-independent spin populations is
\begin{equation}
 K^{(s)}_{ij}=\delta_{ij}\gamma_i^{(s)}-\sqrt{w_iw_j}I_{ij}^{(s)},\qquad
 \gamma_i^{(s)}=\sum_jw_j I_{ij}^{(s)}.
 \label{eq:sm_K}
\end{equation}
The common Born-rate prefactor is suppressed here. The corresponding normalized spin vector is $b_i=\sqrt{w_i}(p_i-\bar p)/\sqrt{\sum_jw_j(p_j-\bar p)^2}$, $\bar p=\sum_iw_i p_i$. It follows that $\Gamma_{z,s}=b^\dagger K^{(s)}b$. The azimuthal dependence of $v_x$ or $v_y$ is a first harmonic, so its in-scattering term vanishes while its escape rate generally depends on $i$. Therefore the mean in-plane initial rate and the normalized operator are
\begin{equation}
 \Gamma_{ab,s}=\frac{\sum_iw_i v_i^2\gamma_i^{(s)}}{\sum_iw_i v_i^2},\qquad
 \widetilde K_s=K^{(s)}/\Gamma_{ab,s}.
\end{equation}
The separately normalized spin and current correlations are functions of dimensionless time $\tau=\Gamma_{ab,s}t$ (including the same overall disorder-rate factor if restored). Their Laplace integrals are
\begin{align}
 \chi_{z,s}(\alpha)&=\int_0^\infty e^{-\alpha\tau}C_{z,s}(\tau)d\tau
 =b^\dagger(\alpha I+\widetilde K_s)^{-1}b,\\
 \chi_{ab,s}(\alpha)&=\frac{\sum_i w_i v_i^2/(\alpha+\gamma_i^{(s)}/\Gamma_{ab,s})}{\sum_iw_i v_i^2}.
 \label{eq:sm_laplace}
\end{align}
Here $\alpha>0$ is a dimensionless inverse observation scale. We define the initial and integrated spin/current quotients as
\begin{equation}
 r_s=\Gamma_{z,s}/\Gamma_{ab,s},\qquad m_s(\alpha)=\chi_{z,s}(\alpha)/\chi_{ab,s}(\alpha).
\end{equation}

\begin{figure}[htbp]
 \centering\includegraphics[width=0.98\linewidth]{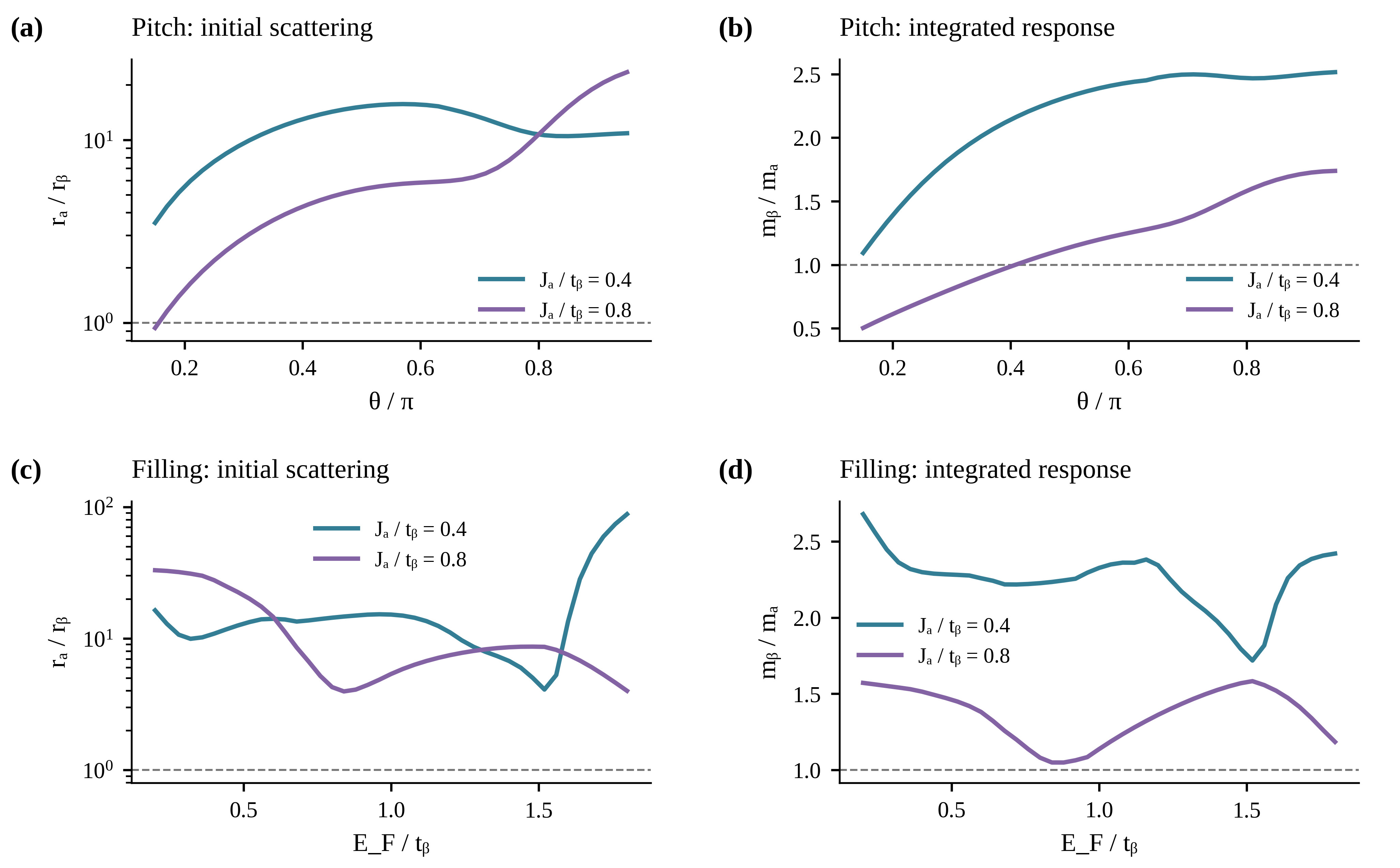}
 \caption{Pitch and electronic filling in the nonrelativistic two-orbital model. Initial contrast $r_A/r_B$ [(a),(c)] and integrated contrast $m_B/m_A$ [(b),(d)] as a function of $\theta$ [(a),(b)] and $E_F$ [(c),(d)]. $V/t_B=0.1$, $J_B=0$, $\alpha=1/6$; the two values of $J_A$ are indicated. For pitch sweeps $E_F/t_B=1$; for filling sweeps $\theta=\pi/2$. The remaining parameters are specified in Eq.~\eqref{eq:sm_modelpars}. The unity lines identify equal response between channels.}
 \label{fig:sm2}
\end{figure}

The pitch and filling change the spin and orbital composition of the Fermi surface. Figure~\ref{fig:sm2} shows that the channel preference can reverse as these quantities vary, even at fixed hybridization.

\section{Relativistic extension and spin-direction selectivity}
\label{sec:sm_soc}
Spin--orbit coupling (SOC) allows uniform transverse spin populations in the four-layer helix ($\theta=\pi/2$). With $\tau_y$ the orbital Pauli matrix in the $(A,B)$ basis, the onsite SOC perturbation is $H_{\rm SOC}=\lambda\tau_y\otimes\sigma_y$ on each layer. It couples real same-parity orbitals and is even under time reversal of the nonmagnetic parent; it represents a symmetry-lowered onsite SOC coupling. In the layer basis the diagonal onsite blocks are $\epsilon_oI+J_o(\cos l\theta\,\sigma_x+\sin l\theta\,\sigma_y)+a_o k_\parallel^2I$; the $A$--$B$ block is $VI-i\lambda\sigma_y$. Interlayer hopping is $-t_{z,o}I$ with a magnetic Bloch phase $e^{iQ}$ on the cell-boundary bond, where $Q$ is the dimensionless folded momentum. The Hamiltonian has 16 spinor bands. The same positive-definite radial construction, Eq.~\eqref{eq:sm_radius}, is applied in this basis, with $D$ repeated over four layers.

For the spin component $\beta=x,y,z$, $p_{i\beta}=\langle u_i|{1}_{8}\otimes\sigma_\beta|u_i\rangle$. The scalar channel is defined by independent layer-local projectors $P_{ls}=|l,s\rangle\langle l,s|\otimes I$ and intensity $I_{ij}^{(s)}=\sum_l|\langle u_i|P_{ls}|u_j\rangle|^2$, not a coherent sum over the layers. We use Eq.~\eqref{eq:sm_K} and the same normalized population correlations, replacing $p_z$ by $p_\beta$. The variance $\mathcal V_\beta=\sum_iw_i(p_{i\beta}-\bar p_\beta)^2$ is the normalization of the spin preparation. If it vanishes, no normalized population response for that component is defined. For $\lambda=0$ the ideal spin-spiral symmetry gives vanishing uniform transverse diagonal spin in a generalized-Bloch basis. Within exactly degenerate blocks the diagonal/coherence distinction requires a specified basis; the population treatment is not a gauge-independent description of arbitrary coherent preparations.

\begin{figure}[!htbp]
 \centering\includegraphics[width=0.98\linewidth]{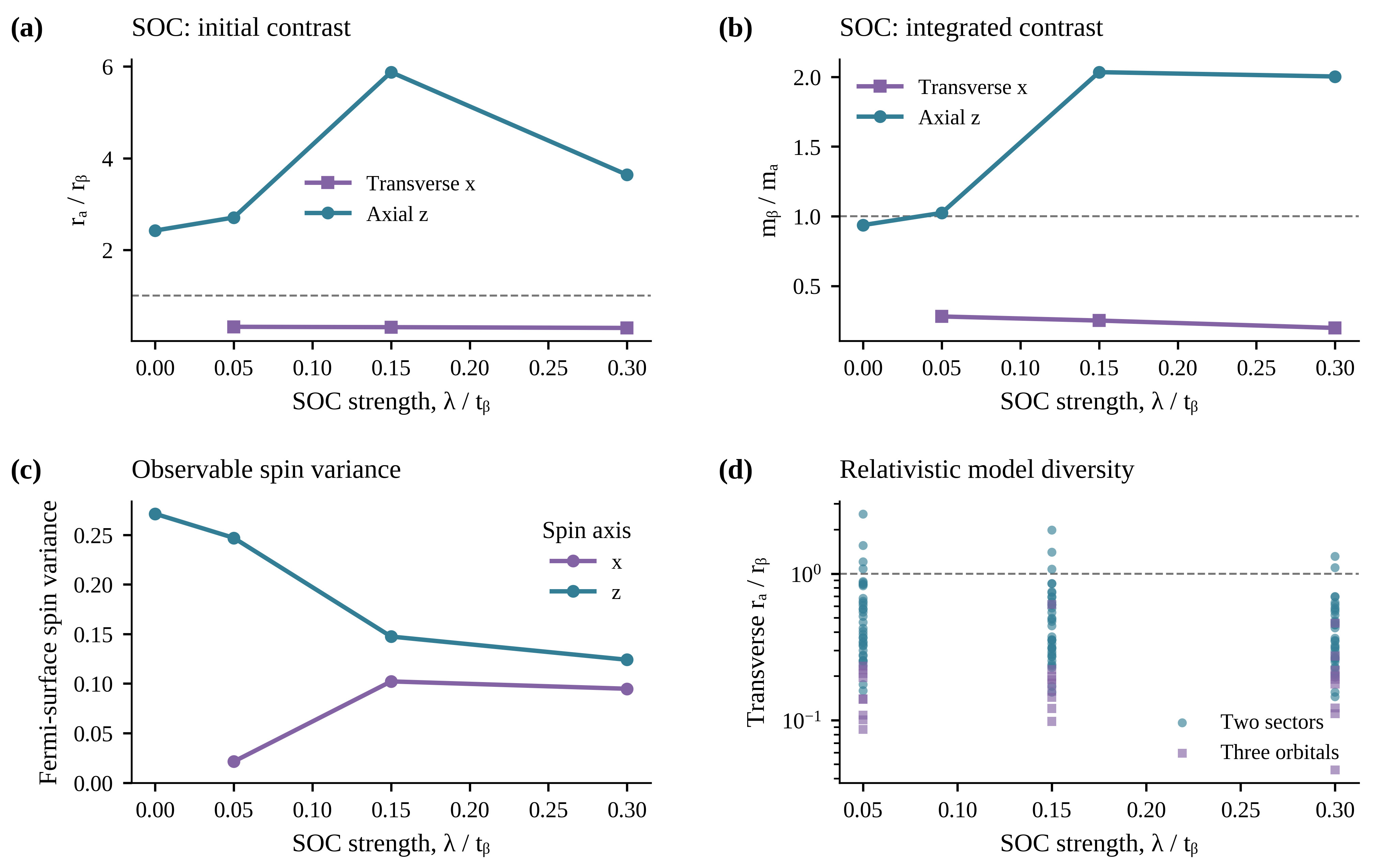}
 \caption{Relativistic model extensions. (a) Initial and (b) integrated channel contrast for axial $z$ and transverse $x$ populations of the two-orbital helix at $J_A/t_B=0.8$, $V/t_B=0.25$, $E_F/t_B=1$, $\theta=\pi/2$, and $\alpha=1/6$. (c) Fermi-surface variance of the corresponding spin observable; the vanishing transverse variance at zero SOC does not define a normalized response. (d) Transverse initial contrast across the two- and three-orbital scans described in the text.}
 \label{fig:sm3}
\end{figure}

For $J_A/t_B=0.8$, $V/t_B=0.25$, $E_F/t_B=1$, Fig.~\ref{fig:sm3}(a--c) shows that SOC generates a transverse population variance and can produce opposite axial and transverse channel preferences.

To investigate the role of internal orbital structure, we introduce a three-orbital extension with orbitals $A_1,A_2,B$. The parameters $(a_o,t_{z,o},\epsilon_o,J_o)$ in model units are $(0.25,0.4,0.15,J_A)$, $(0.35,0.3,0.55,J_A)$ and $(1,0.55,-0.15,J_B)$, respectively. Within each layer, the $A_1$--$A_2$ block is $0.1I-i\lambda\sigma_y$ and the $A_1$--$B$ block is $VI$; there is no direct $A_2$--$B$ coupling. Channel $A$ acts on the combined $A_1,A_2$ subspace within each layer, and $B$ on the $B$ subspace; scattering from distinct layers is again independent. This defines a 24-band model. Figure~\ref{fig:sm3}(d) compares transverse initial contrasts from the two-orbital scan ($J_A/t_B=0.2,0.4,0.8,1.2$, $V/t_B=0.1,0.25,0.5$, $E_F/t_B=0.5,1,1.5$, $J_B=0$) and the three-orbital scan ($J_A/t_B=0.8$, $E_F/t_B=1$, $J_B/t_B=0.05,0.15,0.3$, same $V$ values). Both use $\lambda/t_B=0.05,0.15,0.3$. 

\section{Spectral origin of the reversal of relaxation ordering}
\label{sec:sm_spectral}

For the spectral analysis, let $b_{O,i}=\sqrt{w_i}(O_i-\overline O)/\sqrt{\sum_jw_j(O_j-\overline O)^2}$, with $\overline O=\sum_jw_jO_j$. The current preparations include the azimuthal dependence of $v_x$ and $v_y$.

For either channel the symmetrized operator of Eq.~\eqref{eq:sm_K} is positive semidefinite. Indeed, for any vector $b_i=\sqrt{w_i}d_i$,
\begin{equation}
 b^\dagger K^{(s)}b=\frac12\sum_{ij}w_iw_j I_{ij}^{(s)}|d_i-d_j|^2\geq0.
 \label{eq:sm_dirichlet2}
\end{equation}
It has a stationary number mode with components $\sqrt{w_i}$. Centering removes the overlap with this mode. If additional conservation laws exist, their stationary overlap must also be excluded from a zero-frequency relaxing response. For the finite-$\alpha$ response no inverse on a nullspace is required. The initial slope is $\Gamma_{O,s}=b_O^\dagger K^{(s)}b_O$ (with the common Born-rate scale restored when necessary). For the in-plane reference $\Gamma_{ab,s}=(\Gamma_{v_x,s}+\Gamma_{v_y,s})/2$. Define $\widetilde K_s=K^{(s)}/\Gamma_{ab,s}$ on the full angle-dependent population space. Equation~\eqref{eq:sm_K} is its spin-sector reduction before normalization. The current-sector reduction is a diagonal escape-rate operator, as in Eq.~\eqref{eq:sm_laplace}. Both are generated by the same scattering kernel.

Let $\widetilde K_s|n,s\rangle=\lambda_{n,s}|n,s\rangle$, with orthonormal eigenvectors and $\lambda_{n,s}\geq0$. The population evolves as $\exp(-\widetilde K_s\tau)$, with $\tau=\Gamma_{ab,s}t$. Expanding $|b_O\rangle$ in this basis yields
\begin{align}
 C_{O,s}(\tau)&=\langle b_O|e^{-\widetilde K_s\tau}|b_O\rangle
 =\sum_n w_{On,s}e^{-\lambda_{n,s}\tau},\qquad
 w_{On,s}=|\langle n,s|b_O\rangle|^2,\quad \sum_n w_{On,s}=1,\label{eq:sm_spectralC}\\
 \gamma_{O,s}&=-C'_{O,s}(0)=\sum_nw_{On,s}\lambda_{n,s},\label{eq:sm_spectralrate}\\
 \chi_{O,s}(\alpha)&=\int_0^\infty e^{-\alpha\tau}C_{O,s}(\tau)d\tau
 =\sum_n\frac{w_{On,s}}{\alpha+\lambda_{n,s}}.
 \label{eq:sm_spectralchi}
\end{align}
The mean in-plane correlation has the same representation with $w_{ab,n,s}=(w_{v_xn,s}+w_{v_yn,s})/2$ in a common full collision basis, so $\gamma_{ab,s}=1$. The rates $\gamma_{O,s}$ and $\lambda_{n,s}$ are dimensionless.

Because $x\mapsto(\alpha+x)^{-1}$ is strictly convex for $\alpha+x>0$, Jensen's inequality applied to Eq.~\eqref{eq:sm_spectralchi} gives
\begin{equation}
 h_{O,s}(\alpha)\equiv(\alpha+\gamma_{O,s})\chi_{O,s}(\alpha)\geq1.
 \label{eq:sm_shape}
\end{equation}
Equality holds if all modes with nonzero weight have the same eigenvalue. Equivalently, Cauchy--Schwarz applied to $\sqrt{w_{On,s}(\alpha+\lambda_{n,s})}$ and $\sqrt{w_{On,s}/(\alpha+\lambda_{n,s})}$ proves this bound. For $r_s=\gamma_{z,s}$, define $\mathcal H_s=h_{z,s}/h_{ab,s}$, written $H_s$ in Fig.~S4. The integrated ratio is
\begin{align}
 m_s(\alpha)&=\frac{1+\alpha}{r_s+\alpha}\mathcal H_s(\alpha),\\
 \frac{m_B}{m_A}&=\frac{r_A+\alpha}{r_B+\alpha}\frac{\mathcal H_B}{\mathcal H_A}.
 \label{eq:sm_shapecontrast}
\end{align}
If $r_A>r_B$, the initial criterion favors $B$. The integrated criterion instead favors $A$ precisely when $\mathcal H_B/\mathcal H_A<(r_B+\alpha)/(r_A+\alpha)$. At $\alpha=0$, provided that both normalized observables have finite relaxing integrals $T_{O,s}=\chi_{O,s}(0)$, Eq.~\eqref{eq:sm_shapecontrast} reduces to $(r_A/r_B)(\mathcal H_B/\mathcal H_A)$, where $h_{O,s}=\gamma_{O,s}T_{O,s}$. A ratio of unity between spectral factors recovers the reciprocal-rate relation; it does not require each observable to be a single mode. If a conserved component carries weight $w_0>0$, its contribution is $w_0/\alpha$ and the strict zero-frequency formula for the total integral is not applicable.

The $q$ integral for Fig.~2 and Figs.~S2, S4(a--c), and S5 uses 3072 midpoint samples; the radial and azimuthal integrations are analytic. Figure~S4 extends the spectral interpretation to the zero-frequency limit. The relative shape factor reveals how slow spin and current modes shift the channel preference beyond the initial-rate criterion.

The spin-sector calculation can be carried out without constructing a dense scattering matrix. In this nonrelativistic rotating frame the eigenvectors are real. For orbital spinor components $(x_{is},y_{is})$, let $Z_{is}=(x_{is}^2,y_{is}^2,\sqrt{2}x_{is}y_{is})$. Then $I^{(s)}_{ij}=(x_{is}x_{js}+y_{is}y_{js})^2=Z_{is}\cdot Z_{js}$, and $K^{(s)}=D_s-F_sF_s^T$ with $(D_s)_{ii}=\gamma_i^{(s)}$, $(F_s)_{i\mu}=\sqrt{w_i}Z_{is,\mu}$. The diagonal entries and low-rank factor are divided by $\Gamma_{ab,s}$ and $\sqrt{\Gamma_{ab,s}}$, respectively. For a normalized diagonal matrix $D$ and factor $F$ one may evaluate the spin response using
\begin{equation}
 (D+\alpha I-FF^T)^{-1}=A^{-1}+A^{-1}F(I-F^TA^{-1}F)^{-1}F^TA^{-1},\quad A=D+\alpha I.
 \label{eq:sm_woodbury}
\end{equation}
At zero frequency the stationary number projector is added before inversion on the centered relaxing subspace.

\begin{figure}[!htbp]
 \centering\includegraphics[width=0.98\linewidth]{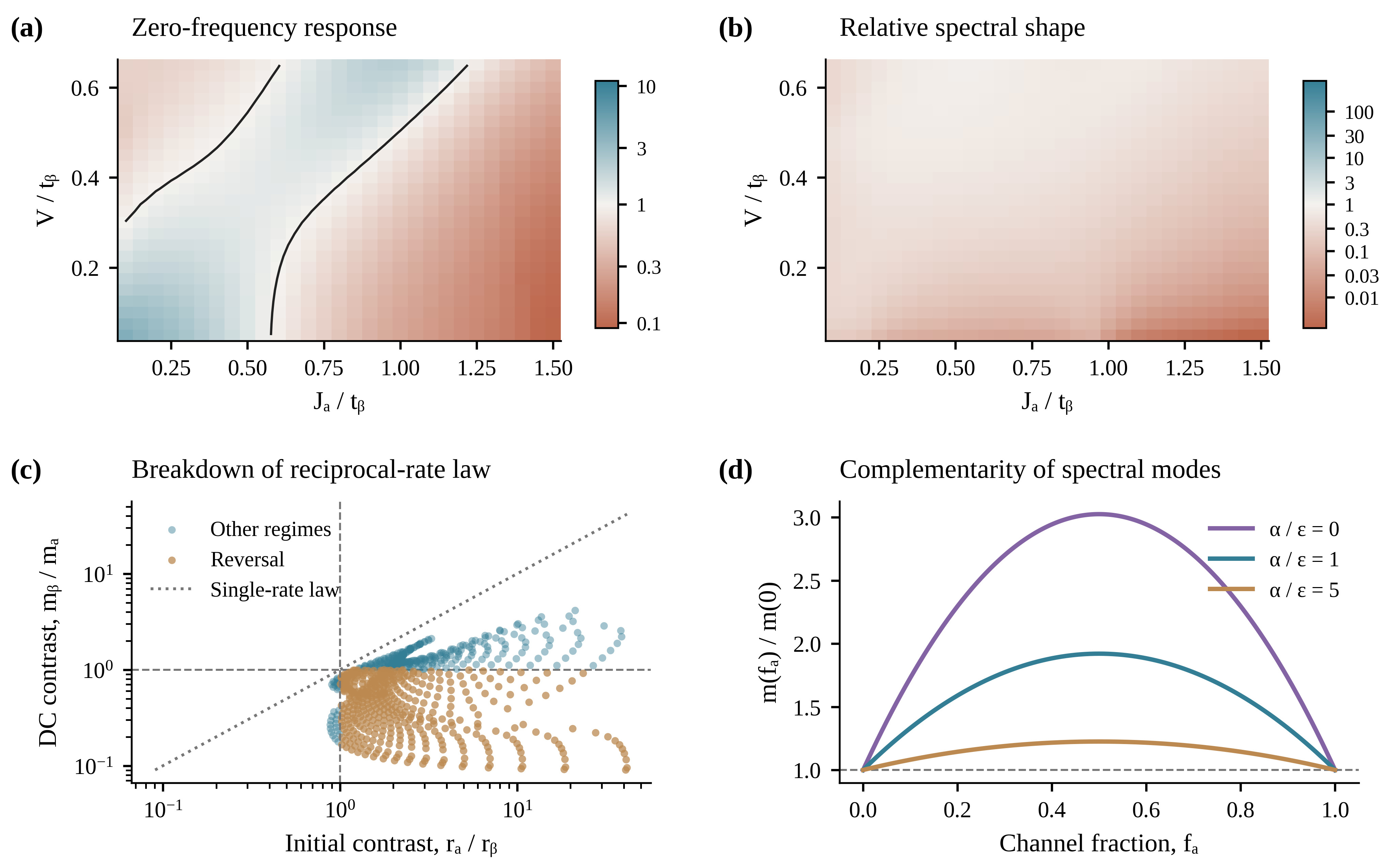}
 \caption{Spectral shape and the breakdown of the single-rate description. (a) Zero-frequency integrated contrast $m_B(0)/m_A(0)$ and (b) relative spectral factor $\mathcal H_B(0)/\mathcal H_A(0)$ on the grid of main Fig.~2. (c) Zero-frequency integrated versus initial contrast. The dotted diagonal corresponds to equal relative spectral factors; orange points satisfy $r_A/r_B>1$, $m_B/m_A<1$. (d) Three-mode model of Sec.~\ref{sec:sm_mix}, with $\Lambda/\epsilon=10$ and common pure-channel initial current rate. Curves show $m(f_A,\alpha)/m(0,\alpha)$ for the indicated $\alpha/\epsilon$.}
 \label{fig:sm4}
\end{figure}
\FloatBarrier

\section{Complementary orbital scattering channels}
\label{sec:sm_mix}

Suppose independent dilute disorder populations have nonnegative Born strengths $c_A,c_B$, proportional to their concentrations times squared local matrix elements for ideal point scatterers. The disorder average eliminates cross terms between independent zero-mean fluctuations, giving $K_{\rm raw}=c_A K^{(A)}+c_B K^{(B)}$. The mean initial current rate is $\Gamma_{ab}=c_A\Gamma_{ab,A}+c_B\Gamma_{ab,B}$, with the latter two rates defined for unit Born prefactors. Provided the total current rate is nonzero,
\begin{align}
 f_A&=\frac{c_A\Gamma_{ab,A}}{c_A\Gamma_{ab,A}+c_B\Gamma_{ab,B}},\\
 \widetilde K(f_A)&=f_A\widetilde K_A+(1-f_A)\widetilde K_B,\qquad
 r(f_A)=f_A r_A+(1-f_A)r_B.
 \label{eq:sm_mixture}
\end{align}
The fraction $f_A$ measures the contribution of channel $A$ to the initial current decay. The normalized mixture retains unit initial current rate. Integrated responses depend on the inverse collision operator and need not interpolate linearly between pure channels~\cite{Cepellotti2016,Kim2019}.

For $\alpha>0$ define $R(f)=[\alpha I+\widetilde K(f)]^{-1}$ and $|x_O\rangle=R(f)|b_O\rangle$, with $f=f_A$ and fixed normalized preparation. Differentiating $R^{-1}R=I$ gives $dR/df=-R\Delta K R$, $\Delta K=\widetilde K_A-\widetilde K_B$. Therefore
\begin{align}
 \frac{d\chi_O}{df}&=-\langle x_O|\Delta K|x_O\rangle,\\
 \frac{d\ln m}{df}&=\frac{\langle x_{ab}|\Delta K|x_{ab}\rangle}{\chi_{ab}}-
 \frac{\langle x_z|\Delta K|x_z\rangle}{\chi_z}.
 \label{eq:sm_derivative}
\end{align}
The notation $\langle x_{ab}|\Delta K|x_{ab}\rangle$ denotes the mean of the two current quadratic forms, not a coherent sum of current vectors. Since $d^2\chi_O/df^2=2\langle \Delta K x_O|R|\Delta K x_O\rangle\geq0$, each response is convex in $f$, but their ratio need not be. A sufficient condition for some interior composition to exceed both endpoints is $m'(0)>0$ and $m'(1)<0$, because $m$ is positive and continuous. This is a sufficient, not necessary, condition and does not guarantee a unique maximum. The same derivation works at zero frequency on a common positive relaxing subspace. If a nullspace changes with composition, the zero-frequency total integral must be treated separately. These statements require a self-adjoint population generator; a coherent Liouvillian requires distinct left and right resolvent vectors.

Let two orthogonal modes carry equal current weights, and a third carry the spin observable. The normalized preparations are $b_{ab}=(1,1,0)^T/\sqrt{2}$, $b_z=(0,0,1)^T$. Choose the collision rates
\begin{equation}
 K_A=\mathrm{diag}(\epsilon,\Lambda,\gamma),\qquad
 K_B=\mathrm{diag}(\Lambda,\epsilon,\gamma),\qquad 0<\epsilon<\Lambda,\quad\gamma>0.
\end{equation}
Here these are raw rates on a common scale; both initial current slopes equal $(\epsilon+\Lambda)/2$. Rescaling them by that factor yields the unit-current convention, with a corresponding rescaling of $\alpha$. At mixture $f$ the two current rates are $\lambda_1=f\epsilon+(1-f)\Lambda$ and $\lambda_2=f\Lambda+(1-f)\epsilon$, with unchanged spin rate $\gamma$. It follows that
\begin{align}
 \chi_{ab}(f,\alpha)&=\tfrac12\left[(\alpha+\lambda_1)^{-1}+(\alpha+\lambda_2)^{-1}\right],\qquad
 \chi_z(f,\alpha)=(\alpha+\gamma)^{-1},\\
 \frac{m(f,\alpha)}{m(0,\alpha)}&=\frac{(\Lambda+\epsilon+2\alpha)^2-(\Lambda-\epsilon)^2(2f-1)^2}
 {4(\Lambda+\alpha)(\epsilon+\alpha)}.
 \label{eq:sm_three_mode}
\end{align}
Since $\lambda_1+\lambda_2$ is constant, the current inverse moment is smallest when their difference vanishes. The maximum at $f=1/2$ exceeds either pure result by the factor $1+(\Lambda-\epsilon)^2/[4(\Lambda+\alpha)(\epsilon+\alpha)]$. Figure~\ref{fig:sm4}(d) uses $\Lambda/\epsilon=10$ and $\alpha/\epsilon=0,1,5$; the maximum decreases with increasing $\alpha$. Complementarity therefore does not require noncommuting collision operators.

For the rotationally symmetric in-plane dispersion, define the normalized current weight $\beta_i=w_iv_i^2/\sum_jw_jv_j^2$ and channel-normalized escape rate $d_{is}=\gamma_i^{(s)}/\Gamma_{ab,s}$. Both pure-channel means $\sum_i\beta_i d_{is}$ equal one. The first angular harmonic has no scattering-in term for the local isotropic disorder, so the exact current response at mixture $f$ is
\begin{equation}
 \chi_{ab}(f,\alpha)=\sum_i\frac{\beta_i}{\alpha+fd_{iA}+(1-f)d_{iB}}.
 \label{eq:sm_currentmix}
\end{equation}
For $J_A/t_B=0.8$ and $V/t_B=0.1$, partition the circles into $\mathcal Q_A=\{i:d_{iA}>d_{iB}\}$ and $\mathcal Q_B=\{i:d_{iB}>d_{iA}\}$. Although the subsets carry comparable initial current norm, the integrated current is dominated by $\mathcal Q_B$ for pure $A$ and by $\mathcal Q_A$ for pure $B$. The more weakly scattered subset carries about $90\%$ of the integrated current for either pure channel; the two contributions become comparable in the mixture. Mixing suppresses both slow contributions. This is the microscopic origin of the interior maximum in Fig.~2(c,d).

\begin{figure}[!htbp]
 \centering\includegraphics[width=0.98\linewidth]{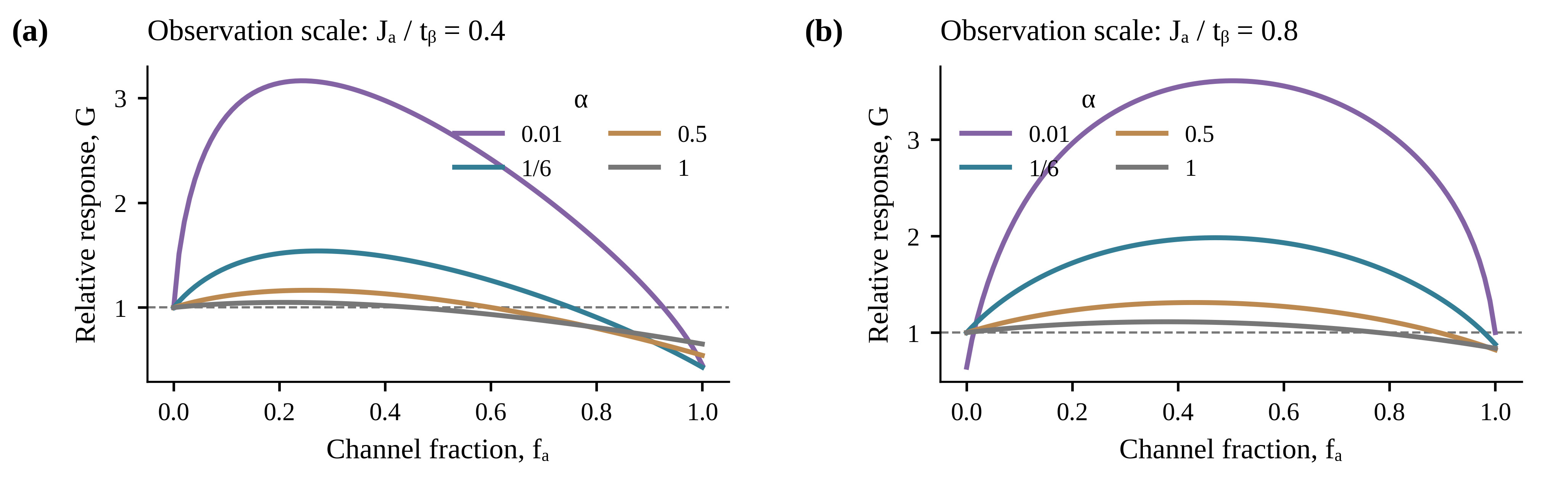}
 \caption{Observation-scale dependence of disorder complementarity. Integrated response $\mathcal G=m(f_A,\alpha)/\max[m(0,\alpha),m(1,\alpha)]$ for (a) $J_A/t_B=0.4$ and (b) $0.8$, with $V/t_B=0.1$, $\theta=\pi/2$, $E_F/t_B=1$. Each curve uses a common $\alpha$ for the mixture and its pure-channel references. The dashed line marks the best pure channel. $f_A$ is the initial-current scattering fraction.}
 \label{fig:sm5}
\end{figure}

Figure~\ref{fig:sm5} shows that the enhancement is strongest at small $\alpha$, where slow modes contribute most strongly. At large $\alpha$, the expansion $\chi_O=\alpha^{-1}-\gamma_O\alpha^{-2}+O(\alpha^{-3})$ gives $m=1+(1-r)/\alpha+O(\alpha^{-2})$. The initial slope determines the leading correction, and $m\to1$. Thus the observation scale controls the importance of the complementary slow-mode contributions.

\section{Electronic structure and orbital partition in EuCuAs}
\label{sec:sm_material}
Neutron and x-ray scattering establish a planar Eu helix in EuCuAs below the N\'eel temperature near 14.5 K, and magnetic-field-dependent studies connect magnetic order, band topology, and transport~\cite{Soh2024,May2023,Roychowdhury2023,May2024}. We adopt a commensurate four-layer helix. The $1\times1\times2$ magnetic cell of the hexagonal chemical structure contains four formula units, with successive Eu moment orientations $+x,+y,-x,-y$. The propagation vector is $(0,0,1/2)$ in chemical reciprocal coordinates. The Cartesian $z$ axis is along $c$; $x$ and $y$ span the basal plane. 
\begin{table}[htbp]\centering
\caption{Fractional positions of the adopted magnetic cell, in species order. Eu moments are ordered along increasing height.}
\begin{tabular}{cllll}\hline
Species & 1 & 2 & 3 & 4\\\hline
Eu & $(0,0,0)$ & $(0,0,1/4)$ & $(0,0,1/2)$ & $(0,0,3/4)$\\
Cu & $(1/3,2/3,3/8)$ & $(2/3,1/3,1/8)$ & $(1/3,2/3,7/8)$ & $(2/3,1/3,5/8)$\\
As & $(1/3,2/3,1/8)$ & $(2/3,1/3,3/8)$ & $(1/3,2/3,5/8)$ & $(2/3,1/3,7/8)$\\\hline
\end{tabular}
\end{table}
The density functional theory (DFT) calculations use the projector augmented-wave (PAW) method in the Vienna Ab initio Simulation Package (VASP)~\cite{Blochl1994,Kresse1999,Kresse1996}, Perdew--Burke--Ernzerhof (PBE) exchange and correlation~\cite{PBE1996}, and the rotationally invariant Hubbard correction of Dudarev \emph{et al.}~\cite{Dudarev1998}, with $U_{\mathrm{eff}}=5$ eV on Eu $4f$ states. The Eu dataset includes $4f$ electrons in the valence. Spin--orbit coupling (SOC) is retained in the electronic model used for the material response. The electronic-structure and Wannier inputs are listed in Table~\ref{tab:mat_dft}.
\begin{table}[htbp]\centering\small
\caption{Electronic and Wannier settings for EuCuAs. Energies are in the absolute VASP eigenvalue convention.}\label{tab:mat_dft}
\begin{tabular}{ll}\hline
Setting & Value\\\hline
Plane-wave cutoff & 480 eV\\
DFT magnetic-cell mesh & $9\times9\times7$, $\Gamma$ centered\\
SOC export & \texttt{LNONCOLLINEAR=.TRUE., LSORBIT=.TRUE.}\\
Spin axis & \texttt{SAXIS=0 0 1}\\
Electronic settings & \texttt{PREC=Accurate, LASPH=.TRUE., LREAL=.FALSE.}\\
Symmetry and angular cutoff & \texttt{ISYM=-1, LMAXMIX=6}\\
Fixed-density export & \texttt{ICHARG=11}; 192 bands\\
Wannier dimension & 140 spinors\\
Projection capacities & Cu $s,d$: 48; As $p$: 24; Eu $d$: 40; Eu $f$: 28\\
Outer window & $[-10,13]$ eV\\
Frozen-window input & $[3.3961,6.3961]$ eV\\
Interpolation convention & \texttt{use\_ws\_distance=false}\\
Common Fermi reference & $E_F=4.895338$ eV\\\hline
\end{tabular}
\end{table}

Let $V(\mathbf k)=U^{\rm dis}(\mathbf k)U^{\rm loc}(\mathbf k)$ denote the rectangular isometry constructed by disentanglement and Wannier localization~\cite{Marzari1997,Souza2001,Pizzi2020}. If $H^B$ and $\Sigma_\beta^B$ are the Hamiltonian and dimensionless physical-spin matrices in the original Bloch basis ($\beta=x,y,z$), the common-gauge representation is
\begin{align}
 H^W(\mathbf k)&=V^\dagger H^B(\mathbf k)V,\qquad
 \Sigma_\beta^W(\mathbf k)=V^\dagger\Sigma_\beta^B(\mathbf k)V,\label{eq:mat_gauge}\\
 X^W(\mathbf R)&=\frac{1}{N_k}\sum_{\mathbf k}e^{-2\pi i\mathbf k\cdot\mathbf R}X^W(\mathbf k),\qquad
 X^W(\mathbf k')=\sum_{\mathbf R}e^{2\pi i\mathbf k'\cdot\mathbf R}X^W(\mathbf R),\label{eq:mat_ft}
\end{align}
where $X$ denotes either operator, reduced momenta and integer translation vectors are used, and $N_k$ is the number of input momenta. The physical-spin operator is $S_\beta=(\hbar/2)\Sigma_\beta$. After diagonalizing $H^W$ with eigenvectors $U_{\mathbf k}$, we use
\begin{equation}
 \Sigma_{\beta,\mathbf k}=U_{\mathbf k}^\dagger\Sigma_\beta^W(\mathbf k)U_{\mathbf k},\qquad
 p_{i\beta}=(\Sigma_{\beta,\mathbf k})_{nn},\quad i=(n,\mathbf k).
\end{equation}
The population velocity observable is the diagonal band velocity $v_{i\mu}=\hbar^{-1}\partial_{k_{\mathrm{cart},\mu}}E_i$. For an isolated differentiable eigenvalue this follows from $\partial E_i=\langle u_i|\partial H^W|u_i\rangle$; Eq.~\eqref{eq:mat_ft} gives the derivative of the interpolated Hamiltonian.  At a degeneracy, individual diagonal expectations and diagonal velocities may depend on the choice of eigenvectors in the degenerate block.

Figure~S6 shows the DFT and Wannier bands along two momentum paths. In main Fig.~3(b), the path $-\mathbf k_0\to\Gamma\to+\mathbf k_0$, with $\mathbf k_0=(0,1/2,1/7)$ in magnetic reciprocal coordinates, samples both itinerant and Eu-rich states near $E_F$. The color represents $p_z$ and the marker area increases linearly with Eu occupation. The plotting basis diagonalizes the axial spin matrix within energy blocks separated by less than $1\,\mu$eV.
\begin{figure}[htbp]\centering\includegraphics[width=\linewidth]{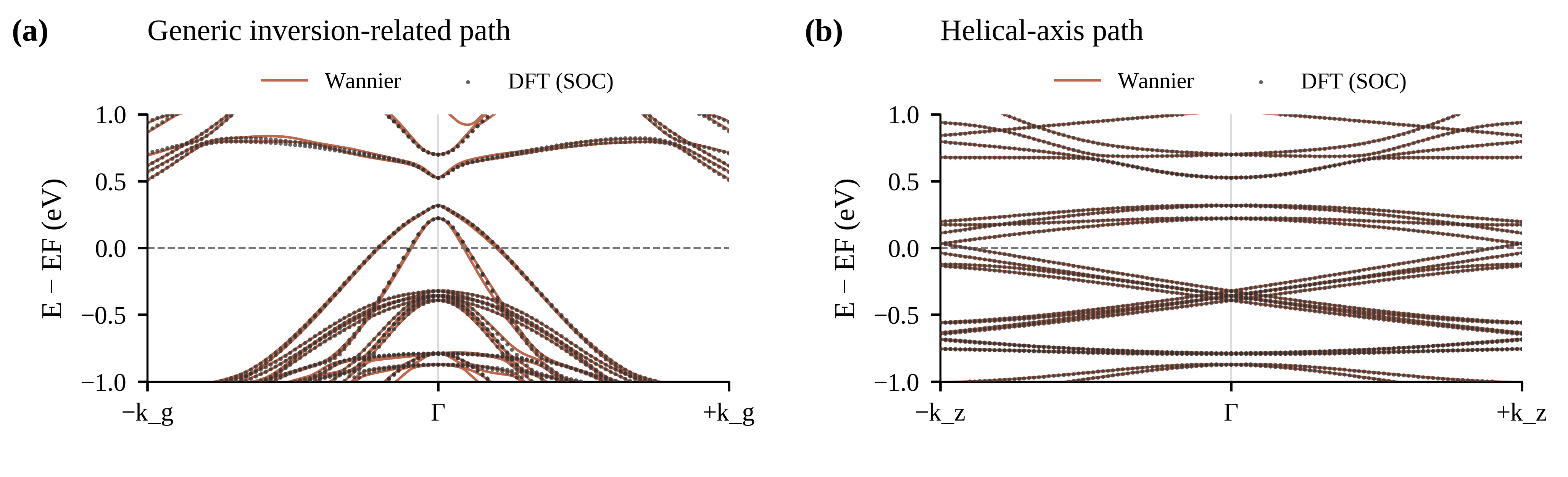}
\caption{DFT (points) and 140-spinor Wannier interpolation (lines), including SOC, along (a) $-\mathbf k_g\to\Gamma\to+\mathbf k_g$, $\mathbf k_g=(0.27,0.11,0.22)$, and (b) the helical-axis path $(0,0,-0.45)\to\Gamma\to(0,0,0.45)$ in magnetic reciprocal coordinates. The energies use the common $E_F$. }\label{fig:sm6}\end{figure}

\par
We partition the Wannier basis into atomic-site subspaces by minimizing periodic center-to-site distances subject to the projection capacities in Table~\ref{tab:mat_dft}. For site $a$ of species $s$, $P_{s,a}=\sum_{\mu\in\mathcal W_{s,a}}|\mu\rangle\langle\mu|$ projects onto its assigned Wannier functions. The weights $q_{i,s,a}=\langle u_i|P_{s,a}|u_i\rangle$, $q_{i,s}=\sum_{a\in s}q_{i,s,a}$ obey $\sum_s q_{i,s}=1$. The Eu sector contains both $d$ and $f$ Wannier functions.

For the near-Fermi shell of Figs.~S7--S10, we retain states with $|E_i-E_F|\le60$ meV on a $15^3$ momentum mesh. The envelope is $w_i=\exp[-(E_i-E_F)^2/(2\sigma^2)]$, $\sigma=15$ meV. Define for a diagonal observable $O_i$,
\begin{equation}
 \bar O=\frac{\sum_i w_i O_i}{\sum_i w_i},\qquad D[O]=\sum_i w_i|O_i-\bar O|^2,\qquad
 F_{O,\mathrm{Eu}}=\frac{\sum_{q_{i,\mathrm{Eu}}>1/2} w_i|O_i-\bar O|^2}{D[O]}.
 \label{eq:mat_normfrac}
\end{equation}
The orbital-resolved norms in Fig.~S7 show that Eu-rich states dominate transverse spin, whereas the velocity norm lies mainly in the complementary sector. Axial spin has a broader orbital distribution. The in-plane speed is $\sqrt{v_x^2+v_y^2}$.
\begin{figure}[htbp]\centering\includegraphics[width=\linewidth]{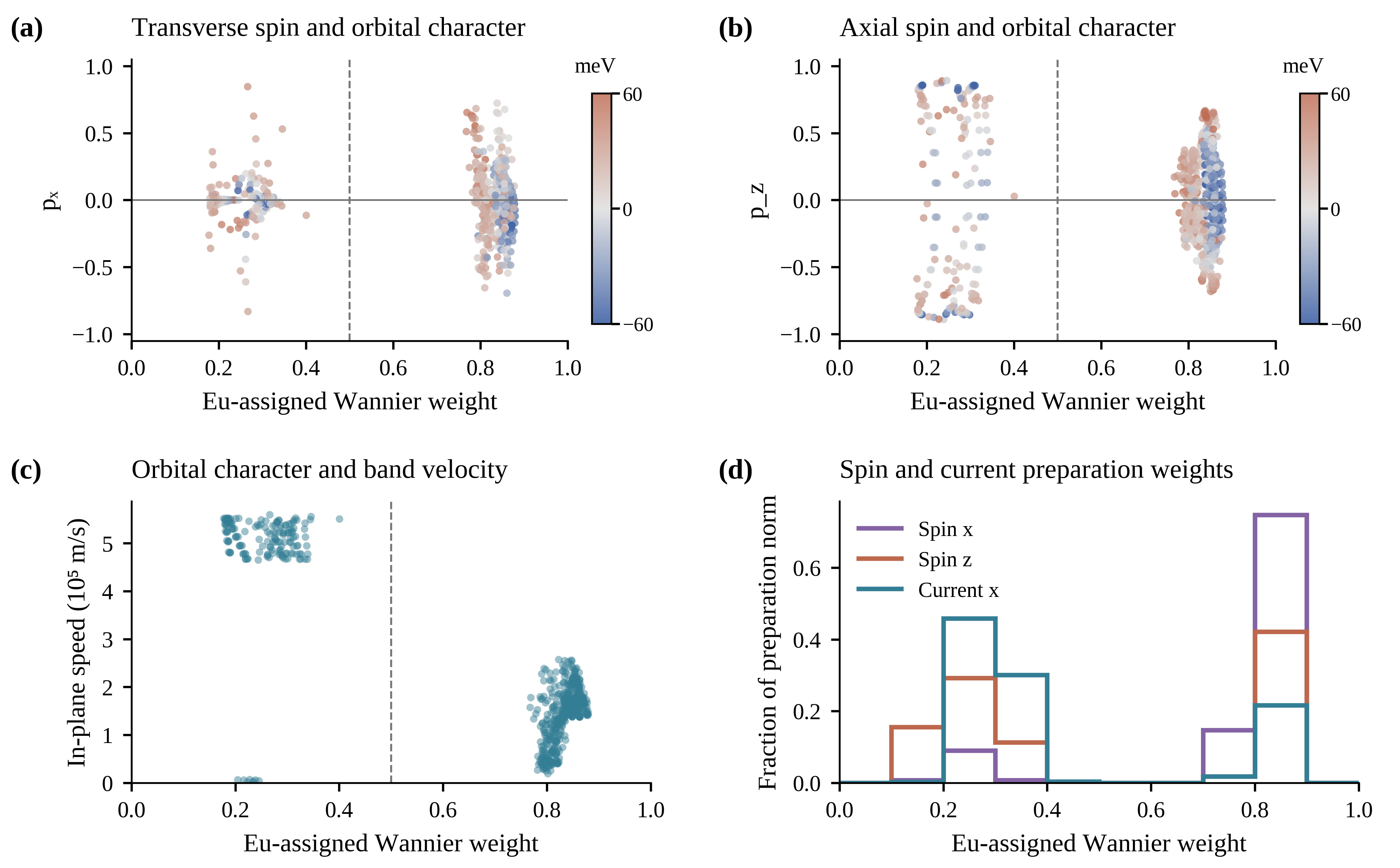}
\caption{Orbital partition of spin and current in the EuCuAs near-Fermi shell. (a) Transverse $p_x$ and (b) axial $p_z$ against Eu-assigned weight; color denotes $E-E_F$. (c) In-plane speed versus the same weight. (d) Separately normalized centered, Gaussian-weighted preparation norms for spin and velocity versus Eu occupation. Dashed lines in (a)--(c) mark the Eu-rich criterion. Individual spin expectations in degenerate subspaces depend on the adopted eigenbasis.}\label{fig:sm7}\end{figure}

\section{Orbital-selective scattering and physical-spin dynamics}
\label{sec:sm_mat_overlap}

We hold the clean Hamiltonian fixed and use independent site-centered perturbations, with equal variance for the four sites of a species. The transition intensity is $I_{ij}^{(s)}=\sum_{a\in s}|\langle u_i|P_{s,a}|u_j\rangle|^2$. Independent fluctuations add intensities across sites, while amplitudes within a site interfere. The projectors describe local potential disorder at fixed magnetic order.

For $q_{i,s,a}>0$, write $P_{s,a}|u_i\rangle=\sqrt{q_{i,s,a}}|\phi_{i,s,a}\rangle$ with $\langle\phi|\phi\rangle=1$. Idempotency gives
\begin{align}
 \langle u_i|P_{s,a}|u_j\rangle&=\langle P_{s,a}u_i|P_{s,a}u_j\rangle,\\
 I_{ij}^{(s)}&=\sum_{a\in s}q_{i,s,a}q_{j,s,a}|\langle\phi_{i,s,a}|\phi_{j,s,a}\rangle|^2,
 \qquad I_{ij}^{(s)}\le I_{ij}^{(s),\mathrm{occ}}=\sum_a q_{i,s,a}q_{j,s,a}.
 \label{eq:mat_factor}
\end{align}
Zero-occupation terms contribute zero. The inequality is Cauchy--Schwarz in the local subspace. Setting the local overlap to unity isolates orbital access; the resulting upper bound on pair intensities need not bound the spin/current quotient.

The Gaussian shell model uses $\eta=10$ meV as the energy-difference width. For diagonal observable $O$ define
\begin{align}
 G_{ij}^{(s)}&=w_i w_j\exp[-(E_i-E_j)^2/(2\eta^2)]I_{ij}^{(s)},\quad G_{ii}^{(s)}=0,\label{eq:mat_bonds}\\
 \mathcal E_s[O]&=\frac12\sum_{ij}G_{ij}^{(s)}|O_i-O_j|^2,\qquad R_s[O]=\mathcal E_s[O]/D[O],\\
 R_{ab,s}&=\tfrac12(R_s[v_x]+R_s[v_y]),\qquad r_{\beta,s}^{\rm pop}=R_s[p_\beta]/R_{ab,s}.
\end{align}
This is the initial rate ratio of the population dynamics in Sec.~S8. With the occupation-only intensity in Eq.~\eqref{eq:mat_factor}, define $F_{\beta,s}=R_s^{\rm actual}[p_\beta]/R_s^{\rm occ}[p_\beta]$ and $F_{ab,s}=R_{ab,s}^{\rm actual}/R_{ab,s}^{\rm occ}$. Then
\begin{equation}
 r_{\beta,s}^{\rm pop}=r_{\beta,s}^{\rm occ}\frac{F_{\beta,s}}{F_{ab,s}}.
 \label{eq:mat_r_factor}
\end{equation}
The current factor is the ratio of the averaged directional forms. Equation~\eqref{eq:mat_r_factor} explains how local compatibility can amplify or suppress relative relaxation even though it reduces the pair intensity. In the axial model [Fig.~S8(a), $J_A/t_B=0.8$, $V/t_B=0.1$, zero SOC], restoring local overlaps reverses the channel ordering. In EuCuAs [Fig.~S8(b)], orbital occupations and local overlaps both favor a larger transverse quotient for Eu than Cu.

Local compatibility contains orbital and spinor information beyond the band spin expectations.

For each unordered pair $(i,j)$, separate the contributions to $R_s[p_x]$ and $R_{ab,s}$ by the number of Eu-rich endpoints ($q_{i,\mathrm{Eu}}>1/2$). Figure~S8(c) shows that pairs with two Eu-rich endpoints contribute much more strongly to the spin form than to the current form, particularly for Cu scattering.

To compare channels on common support, group pairs in bins $b$ of the chosen descriptors. Denote their contributions to the normalized-observable forms by $J_{s,b}$ for in-plane current and $X_{s,b}$ for transverse spin. Define
\begin{equation}
 p_{s,b}=\frac{J_{s,b}}{\sum_cJ_{s,c}},\qquad m_b=\min_s p_{s,b},\quad M=\sum_bm_b,\quad t_b=m_b/M,\qquad r_x^{\rm match}(s)=\sum_{m_b>0}t_b\frac{X_{s,b}}{J_{s,b}}.
 \label{eq:mat_matched}
\end{equation}
All three species enter the common target. The overlap mass $M$ measures the shared normalized current histogram. Momentum and energy refer to the magnitude of the periodic momentum transfer and $|E_i-E_j|$. Conditioning on these quantities reduces the contrast, while conditioning also on Eu-rich endpoint class brings it close to unity [Fig.~S8(d)]. The comparison concerns the shared scattering support, and identifies the orbital character of both endpoints as an important source of the contrast.
\begin{figure}[!htbp]\centering\includegraphics[width=0.93\linewidth]{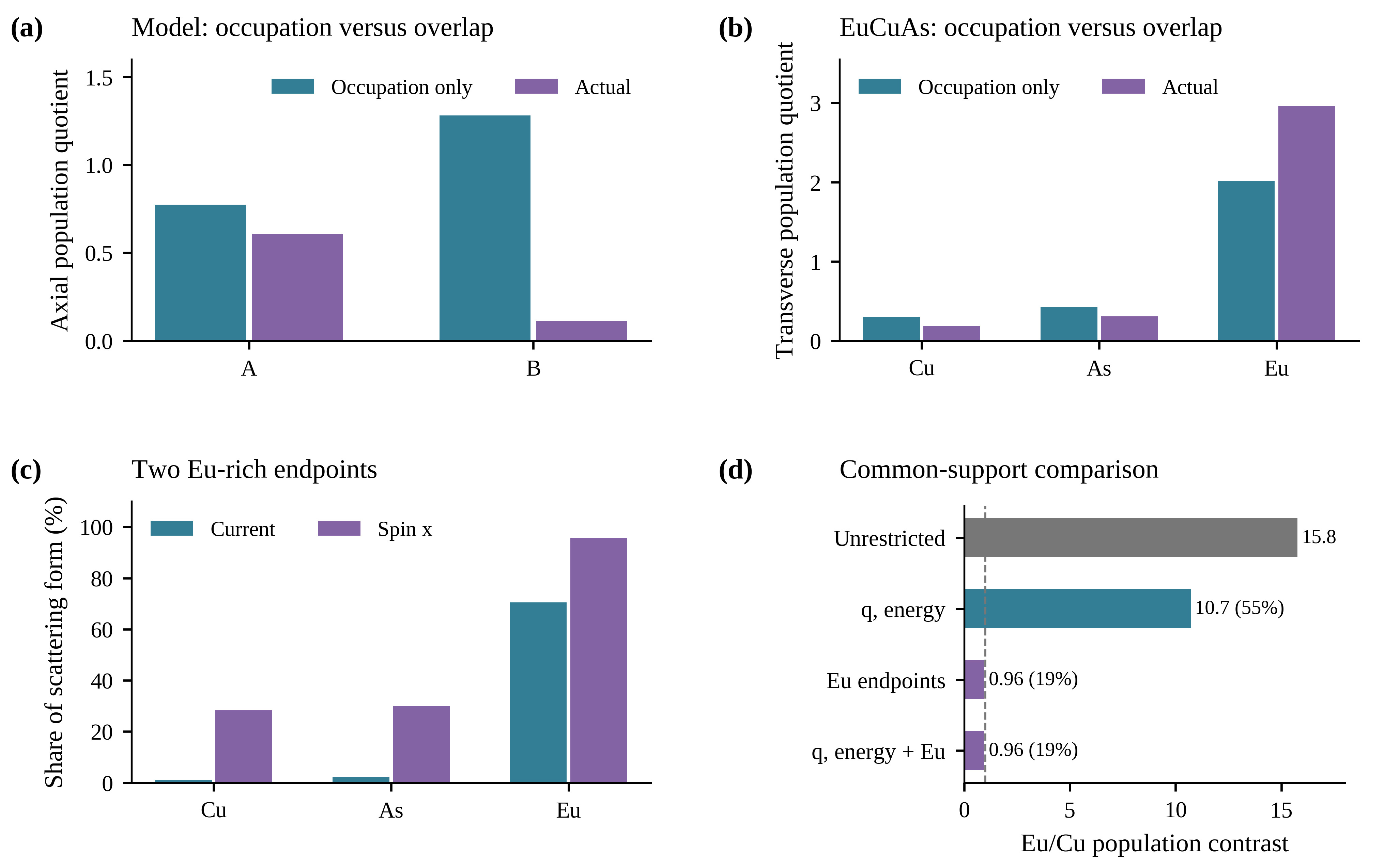}
\caption{Orbital access and local-state compatibility. Actual and occupation-only population quotients for (a) the generic axial model and (b) the EuCuAs transverse shell. (c) Contributions from pairs with two Eu-rich endpoints to the separately normalized current and spin forms. (d) Unrestricted and common-support Eu/Cu contrasts; percentages indicate common current-histogram mass. }\label{fig:sm8}\end{figure}

\subsection{Physical-spin matrices and coherent evolution}
\label{sec:sm_mat_matrix}

For an observable $O$ block diagonal in momentum, use the centered shell norm
\begin{equation}
 \bar O=\frac{\sum_iw_iO_{ii}}{\sum_iw_i},\qquad
 D[O]=\sum_{\mathbf k,n,m}\sqrt{w_{\mathbf k n}w_{\mathbf k m}}
 |O_{\mathbf k,nm}-\bar O\delta_{nm}|^2.
\end{equation}
The fraction of the norm carried by off-diagonal matrix elements of $\Sigma_\beta$ is the corresponding sum over $n\ne m$ divided by $D[\Sigma_\beta]$. Figure~S9(a) shows that transverse spin has substantially greater interband content than axial spin. At degeneracy this partition refers to the chosen energy eigenbasis.

Write $M_{kl}^{s,a}=U_k^\dagger P_{s,a}U_l$ using the retained states at momentum blocks $k,l$. The transition amplitude and matrix screen are
\begin{align}
 (A_{kl}^{s,a})_{nm}&=(M_{kl}^{s,a})_{nm}\sqrt{w_{kn}w_{lm}}\exp[-(E_{kn}-E_{lm})^2/(4\eta^2)],\\
 \mathcal E_s[O]&=\frac12\sum_{k,l,a\in s}\|O_k A_{kl}^{s,a}-A_{kl}^{s,a}O_l\|_F^2,
 \label{eq:mat_matrixform}
\end{align}
where $\|X\|_F^2=\mathrm{Tr}(X^\dagger X)$. Reverse amplitudes are conjugate transposes; same-state forward entries are excluded. For diagonal observables the form reduces to Eq.~\eqref{eq:mat_bonds} and its squared differences. The matrix screening ratio $[\mathcal E_s[\Sigma_\beta]/D[\Sigma_\beta]]/R_{ab,s}$ incorporates local interband spin structure. Figure~S9(b) shows that this structure changes the magnitude of the transverse contrast while preserving the Cu--Eu ordering. This quantity is distinct from the rate of a prepared density matrix.

A microscopic scalar potential $V_{\rm imp}$ obeys $[S_\beta,V_{\rm imp}]=0$; no direct scalar-potential spin torque follows. If $P$ projects onto the retained subspace and $Q=1-P$, insertion of $P+Q$ gives
\begin{equation}
 [PS_\beta P,PV_{\rm imp}P]=P[S_\beta,V_{\rm imp}]P-PS_\beta QV_{\rm imp}P+PV_{\rm imp}QS_\beta P.
\end{equation}
The last terms describe the effect of the subspace projection. The projected matrix form depends on the chosen representation within degenerate blocks and measures compatibility with the local vertex rather than microscopic spin torque~\cite{Baral2016,Vollmar2017,Xu2020}.

The block density-matrix dynamics retains interband elements at each momentum. For jump $L_{kl}^{s,a}=|k\rangle A_{kl}^{s,a}\langle l|$ and dissipator $\mathcal D_s$, the generator is the Gorini--Kossakowski--Sudarshan--Lindblad (GKSL) form~\cite{Gorini1976,Lindblad1976},
\begin{align}
 \mathcal L_s\rho&=-i[H,\rho]/\hbar+c_s\mathcal D_s\rho,\\
 \mathcal D_s\rho&=\sum_{k,l,a\in s}\left(L_{kl}^{s,a}\rho L_{kl}^{s,a\dagger}-\tfrac12\{L_{kl}^{s,a\dagger}L_{kl}^{s,a},\rho\}\right).
 \label{eq:mat_gksl}
\end{align}
This paired-jump bath is trace preserving and unital, with $I$ stationary, and does not impose a Fermi thermal equilibrium. The dissipator is self-adjoint in the Hilbert--Schmidt inner product $\langle A,B\rangle_{\rm HS}=\mathrm{Tr}(A^\dagger B)$. Inserting the jump pair into Eq.~\eqref{eq:mat_gksl} and using cyclicity of the trace gives $-\operatorname{Re}\langle O,\mathcal D_s O\rangle_{\rm HS}=\mathcal E_s[O]$ for Hermitian $O$ and the ordered sum in Eq.~\eqref{eq:mat_matrixform}. The Hamiltonian commutator is skew-adjoint; the complete generator need not be self-adjoint.

Compare the complete $\Sigma_\beta$, the diagonal part, and the energy-filtered $\Sigma_{\beta,<}$, defined by
\begin{equation}
 (\Sigma_{\beta,<})_{k,nm}=(\Sigma_\beta)_{k,nm}\Theta(5\,\mathrm{meV}-|E_{kn}-E_{km}|).
\end{equation}
Here $\Theta$ is the unit step function. For $W=\mathrm{diag}(w_i)$, prepare
\begin{align}
 \widetilde\mu_O&=\frac{\sum_i\sqrt{w_i}O_{ii}}{\sum_i\sqrt{w_i}},\\
 \widetilde B_O&=W^{1/4}(O-\widetilde\mu_OI)W^{1/4},\qquad B_O=\widetilde B_O/\|\widetilde B_O\|_F,\\
 C_{O,s}(t)&=\operatorname{Re}\langle B_O,e^{t\mathcal L_s}B_O\rangle_{\rm HS},\qquad C_{O,s}(0)=1.
\end{align}
The centering makes the preparation traceless. This is a different normalization from the population graph. The real initial slope is $-c_s\langle B_O,\mathcal D_s B_O\rangle_{\rm HS}$; its mean over the two separately normalized current preparations is set to $\Gamma_0=1\,\mathrm{ps}^{-1}$ in nominal model units. In the clean limit
\begin{equation}
 C_{O}^{\rm clean}(t)=\sum_{k,n,m}|(B_O)_{k,nm}|^2\cos[(E_{kn}-E_{km})t/\hbar].
\end{equation}
Thus large off-diagonal spin matrix elements can have a small time-integrated contribution even before dissipative decay. Using the dimensionless time $\tau=\Gamma_0t$, the response is
\begin{equation}
 \chi_{O,s}(\alpha)=\int_0^\infty e^{-\alpha\tau}C_{O,s}(\tau/\Gamma_0)d\tau
 =\operatorname{Re}\langle B_O,(\alpha I-\mathcal L_s/\Gamma_0)^{-1}B_O\rangle_{\rm HS},\quad \alpha>0.
 \label{eq:mat_resolvent}
\end{equation}
The nominal scattering scale sets the competition between precession and population redistribution. The projected site-selective dynamics is related to density-matrix descriptions of spin relaxation~\cite{Xu2020}.

Let $B_<=\sqrt{p}B_d+\sqrt{1-p}B_o$, where $B_d,B_o$ are the normalized orthogonal diagonal and off-diagonal parts of the \emph{same} filtered preparation and $p=\|\mathrm{diag}(B_<)\|_F^2$. With $\mathcal G=(\alpha I-\mathcal L_s/\Gamma_0)^{-1}$,
\begin{align}
 \chi_<={}&p\,\operatorname{Re}\langle B_d,\mathcal G B_d\rangle+(1-p)\operatorname{Re}\langle B_o,\mathcal G B_o\rangle\nonumber\\
 &+\sqrt{p(1-p)}\operatorname{Re}\left[\langle B_d,\mathcal G B_o\rangle+\langle B_o,\mathcal G B_d\rangle\right].
 \label{eq:mat_decomp}
\end{align}
All products are Hilbert--Schmidt; the last line represents signed population--coherence mixing. Figures~S9(c,d) show that the long-time response of the low-energy filtered transverse preparation is dominated by its diagonal component, even though the unfiltered spin matrix has substantial interband weight. This decomposition refers to a fixed preparation; separately normalized full and diagonal curves describe different preparations.
\begin{figure}[htbp]\centering\includegraphics[width=\linewidth]{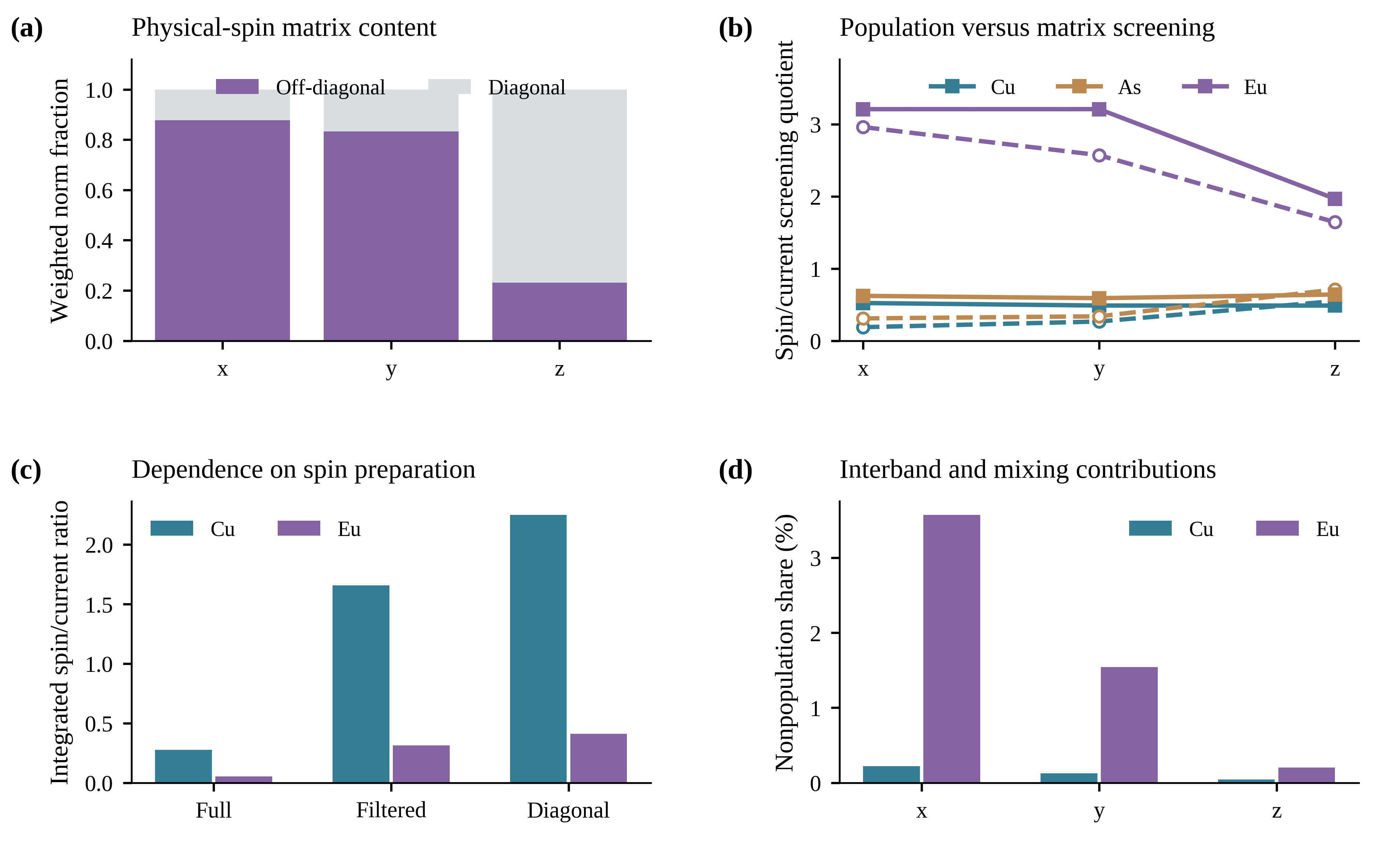}
\caption{Physical-spin matrices and dynamical preparation in the near-Fermi shell. (a) Diagonal and off-diagonal shares of the centered weighted matrix norm. (b) Population (open circles) and full-matrix (filled squares) screening quotients; these are not the initial rates of the prepared matrix dynamics. (c) Integrated current-referenced transverse response for complete, 5 meV filtered, and diagonal spin preparations. (d) Interband and mixing contributions to the response of the same filtered preparation, as defined in Eq.~\eqref{eq:mat_decomp}. Panels (c,d) use $\alpha=1/6$.}\label{fig:sm9}\end{figure}

\section{Spin and current relaxation in EuCuAs}
\label{sec:sm_mat_modes}

The population dynamics follows from the symmetric bonds of Eq.~\eqref{eq:mat_bonds}. For $W=\mathrm{diag}(w_i)$, $L_g=\mathrm{diag}(\sum_jG_{ij})-G$, the weighted collision operator and its symmetric representation are
\begin{equation}
 (C_s f)_i=w_i^{-1}\sum_jG_{ij}^{(s)}(f_i-f_j),\qquad K_s=W^{-1/2}L_gW^{-1/2}\succeq0.
 \label{eq:mat_graph}
\end{equation}
Detailed balance is $w_i\gamma_{ij}=w_j\gamma_{ji}=G_{ij}$ for $\gamma_{ij}=G_{ij}/w_i$. The constant distribution is a null vector of $C_s$, and $\sqrt w$ is the null vector of $K_s$. With $b_{O,i}=\sqrt{w_i}(O_i-\bar O)/\sqrt{D[O]}$, the Rayleigh quotient of $K_s$ is $R_s[O]$. We divide $K_s$ by $R_{ab,s}$ and apply the spectral expansion of Sec.~S4. The Gaussian weights define the near-Fermi energy envelope. Figure~S10 shows the transverse and current correlations, the cumulative spin weight of slow modes, and the spectral shape factors.

The Cu-centered perturbation leaves a larger fraction of transverse spin in slow modes than the Eu-centered perturbation. Consequently, Cu gives the greater relative integrated transverse response. The spectral factors modify the magnitude of the initial contrast, as expected from Eq.~\eqref{eq:sm_shapecontrast}.
\begin{figure}[htbp]\centering\includegraphics[width=\linewidth]{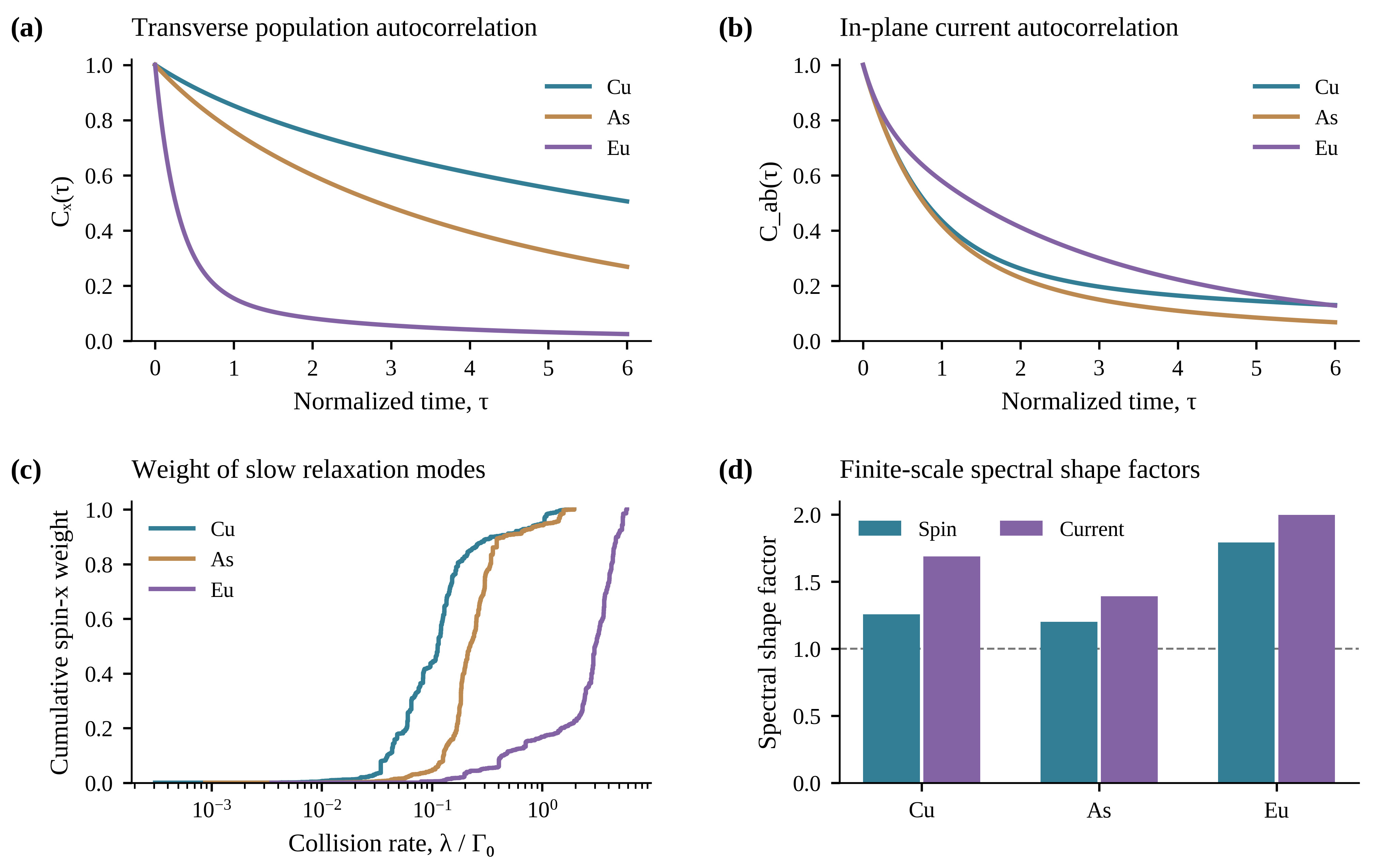}
\caption{Collision spectra of the weighted EuCuAs population graph. (a) $x$-spin and (b) averaged in-plane current autocorrelations. (c) Cumulative weight of spin-$x$ relaxation modes below the indicated positive rate, with negligible stationary weight omitted. (d) Finite-scale spin and current spectral shape factors at $\alpha=1/6$. Each preparation is normalized separately. The time and rate use the mean initial current scale $\Gamma_0$.}\label{fig:sm10}\end{figure}

\subsection{Disorder composition and relative spin retention}

To examine the dependence on disorder composition, we use the Wannier electronic states on a $53^3$ magnetic-momentum mesh at $T=10$ K. The statistical weight of each state is proportional to the derivative of the Fermi--Dirac distribution,
\begin{equation}
 w_i\propto-\frac{\partial n_F(E_i)}{\partial E_i},
 \qquad \sum_i w_i=1.
\end{equation}
States within $|E_i-E_F|\leq12k_BT$ are grouped into energy bins of width $0.8$ meV, with the bin boundaries referenced to $E_F$. The symmetric scattering bonds for species $s$ are
\begin{equation}
 G_{ij}^{(s)}=\sqrt{w_iw_j}\,I_{ij}^{(s)}
 \delta_{\ell_i,\ell_j},
 \qquad G_{ii}^{(s)}=0,
 \label{eq:mat_energy_bonds}
\end{equation}
where $\ell_i$ denotes the energy bin containing state $i$. The collision operators are constructed according to Eq.~\eqref{eq:mat_graph}.

Following Sec.~\ref{sec:sm_mix}, the current-normalized collision operator for independent Cu- and Eu-centered perturbations is
\begin{equation}
 \widetilde K(f_{\mathrm{Cu}})
 =f_{\mathrm{Cu}}\widetilde K_{\mathrm{Cu}}
 +(1-f_{\mathrm{Cu}})\widetilde K_{\mathrm{Eu}},
 \label{eq:mat_mixture}
\end{equation}
where $f_{\mathrm{Cu}}$ is the fraction of the initial in-plane current decay arising from Cu-centered scattering. The initial current-decay rate is therefore independent of disorder composition. For each observable, the integrated response is
\begin{equation}
 \chi_O(f_{\mathrm{Cu}},\alpha)=
 b_O^\dagger
 [\alpha I+\widetilde K(f_{\mathrm{Cu}})]^{-1}b_O.
 \label{eq:mat_mix_response}
\end{equation}
The current response is obtained by averaging the responses of the separately normalized $v_x$ and $v_y$ preparations.

Each energy bin conserves its total population. Denoting the stationary projection by $\Pi_0$ and its observable weight by $f_{0,O}=\|\Pi_0b_O\|^2$, the total response separates into stationary and relaxing contributions,
\begin{equation}
 \chi_O^{\rm tot}(\alpha)=
 \frac{f_{0,O}}{\alpha}
 +(1-f_{0,O})\chi_O^{\rm rel}(\alpha),
 \label{eq:mat_bins}
\end{equation}
where the relaxing response is evaluated using the normalized preparation $(I-\Pi_0)b_O/\sqrt{1-f_{0,O}}$. Main Fig.~3(c) presents the total population response at $\alpha=1/6$.

The distinct roles of Cu- and Eu-centered scattering can be understood by comparing the fractions of spin and current memory retained upon mixing. Taking pure Cu as the reference, define
\begin{equation}
 \mathcal S(f)=\frac{\chi_x(f)}{\chi_x(1)},
 \qquad
 \mathcal J(f)=\frac{\chi_{ab}(f)}{\chi_{ab}(1)},
\end{equation}
where $f=f_{\mathrm{Cu}}$ and the dependence on $\alpha$ is implicit. Their ratio gives
\begin{equation}
 \frac{m^x(f)}{m^x(1)}
 =\frac{\mathcal S(f)}{\mathcal J(f)}.
 \label{eq:mat_memory_balance}
\end{equation}
An enhancement beyond pure Cu requires $\mathcal S(f)>\mathcal J(f)$. In EuCuAs, the combination of the two channels reduces current memory, but the fractional reduction of transverse spin memory is larger. The relative response therefore favors pure Cu. This illustrates the competition between spin and current memory that governs the effectiveness of complementary scattering channels.

\bibliography{references}